\documentclass[letterpaper,twocolumn,10pt]{article}
\usepackage{usenix-2020-09}
\usepackage{color}
\usepackage{tabularray}
\UseTblrLibrary{siunitx}
\usepackage{array}

\usepackage{subcaption}

\usepackage{pifont}
\usepackage{xspace}

\usepackage{amssymb}
\usepackage{amsmath,amsthm}
\usepackage{wasysym}
\usepackage{booktabs,tabularx}
\usepackage{amsfonts}
\usepackage{enumitem}
\usepackage{xcolor,colortbl}
\usepackage{threeparttable}

\usepackage{fp}

\usepackage[skins]{tcolorbox}
\usepackage{textcomp}
\usepackage{varioref}

\usepackage{wasysym}
\usepackage{nicematrix}
\usepackage{fontawesome5}

\usepackage{listings}
\definecolor{mygreen}{rgb}{0,0.6,0}
\definecolor{mymauve}{rgb}{0.58,0,0.82}
\definecolor{mygray}{gray}{0.95}
\definecolor{mygray1}{gray}{0.6}

\usepackage{tikz}
\usepackage{xcolor}
\usepackage{graphicx}
\usepackage{pgf-umlsd}

\usepackage{standalone}
\usepackage{multirow}
\usepackage{adjustbox}
\usepackage{wrapfig}

\usetikzlibrary{positioning}
\usetikzlibrary{shapes,arrows,calc,automata}
\usetikzlibrary{shapes.geometric}
\usetikzlibrary{arrows.meta}
\usetikzlibrary{decorations.pathreplacing}

\usepackage{hyperref}
\definecolor{BrickRed}{HTML}{B6321C}
\hypersetup{
  colorlinks   = true,
  urlcolor     = BrickRed, 
  linkcolor    = blue, 
  citecolor   = blue
}

\usepackage{url}

\usepackage{breakurl}
\usepackage{booktabs}

\newcommand{\cmark}{\ding{51}}
\newcommand{\xmark}{\ding{55}}
\DeclareRobustCommand{\pmark}{\tikz[baseline=-0.6ex]{\draw[line width=0.5pt] (0,0) circle (0.33em); \fill (0,0.33em) arc (90:270:0.33em) -- cycle;}} % half-filled circle: partial support
\newcommand{\rotp}[1]{\rotatebox[origin=l]{90}{#1}}
\usepackage[nameinlink]{cleveref}
\Crefname{requirement}{Req.}{Reqs.}
\Crefname{Requirement}{Req.}{Reqs.}
\Crefname{Research question}{RQ.}{RQs.}
\Crefname{research question}{RQ.}{RQs.}
\Crefname{equation}{Eq.}{Eqs.}
\Crefname{figure}{Fig.}{Figs.}
\Crefname{tabular}{Tab.}{Tabs.}
\Crefname{table}{Tab.}{Tabs.}
\Crefname{section}{Sec.}{Secs.}
\crefname{appendix}{Appx.}{Appxs.}
\Crefname{appendix}{Appx.}{Appxs.}
\crefname{subappendix}{Appx.}{Appxs.}
\Crefname{subappendix}{Appx.}{Appxs.}

\usepackage{multirow}

\usepackage{cleveref}
\definecolor{yl}{HTML}{FCF803}

\newif \ifPPI
\PPIfalse

\newif \ifARXIV
\ARXIVfalse

\usepackage{graphicx}
\usepackage{tcolorbox}
\usepackage{array}
\newcolumntype{N}{@{}m{0pt}@{}}%a fix for array package

\newcounter{observationCounter}
\crefname{observationCounter}{observation}{observations}
\Crefname{observationCounter}{Observation}{Observations}

\newtcolorbox[auto counter]{observation-box}[2][]
{%
  left skip = 0cm,
  size = small,%
  before upper=\par\noindent{},
  colframe = black,%
  colback  = blue!5!white,%
  coltitle = white,%
  title    = {#2},%
  #1,%
  enhanced,%
}

\newcounter{challengecounter}
\crefname{challengecounter}{challenge}{challenges}
\newtcolorbox[auto counter,
              crefname={SC}{SC}
              ]{observation-box-new}[2][]
{%
attach title to upper,after title={:\ },
size = small,%
left skip = 0cm,
colbacktitle=red!10!white,
colback= blue!5!white,
coltitle=black,
title={#2},
fonttitle= \bfseries,
#1
}
\crefname{observation-box-new}{SC}{SC}
\newcounter{requirementCounter}
\crefname{requirementCounter}{requirement}{requirements}
\Crefname{requirementCounter}{Requirement}{Requirements}

\newcounter{researchquestionCounter}
\crefname{researchquestionCounter}{research question}{research question}
\Crefname{researchquestionCounter}{Research question}{Research question}

\crefname{invariantCounter}{invariant}{invariant}
\Crefname{invariantCounter}{Invariant}{Invariant}

\newcounter{myctr}

\newenvironment{mylist}
    {\begin{list}{(\textbf{\arabic{myctr}})}
        {\usecounter{myctr}
        \setlength{\topsep}{0mm}\setlength{\itemsep}{0.5mm}
        \setlength{\parsep}{0.5mm}
        \setlength{\itemindent}{0mm}\setlength{\partopsep}{0mm}
        \setlength{\labelwidth}{-2mm}
        \setlength{\leftmargin}{1mm}}
    }
    {\end{list}}

\newcommand{\myparagraph}[1]{\noindent\textbf{#1.}}

\let\oldding\ding% Store old \ding in \oldding
\renewcommand{\ding}[2][1]{\scalebox{#1}{\oldding{#2}}}% Scale \oldding via optional argument

\AddToHook{cmd/appendix/before}{\def\cref@section@alias{appendix}\def\cref@subsection@alias{appendix}}

\definecolor{mygreen1}{RGB}{169, 209, 142}
\definecolor{myyellow1}{RGB}{255, 230, 153}
\definecolor{myblue1}{RGB}{180, 199, 231}

\newcommand{\splitatcommas}[1]{%
  \begingroup
  \begingroup\lccode`~=`, \lowercase{\endgroup
    \edef~{\mathchar\the\mathcode`, \penalty0 \noexpand\hspace{0pt plus 1em}}%
  }\mathcode`,="8000 #1%
  \endgroup
}

\newcolumntype{?}{!{\vrule width 1pt}}

\theoremstyle{definition}

\usepackage{makecell}

\newcolumntype{R}[2]{%
    >{\adjustbox{angle=#1,lap=\width-(#2)}\bgroup}%
    l%
    <{\egroup}%
}
\definecolor{Gray}{gray}{0.85}

\newcolumntype{a}{>{\columncolor{Gray}}c}
\newcolumntype{b}{>{\columncolor{white}}c}

\colorlet{punct}{red!60!black}
\definecolor{background}{gray}{0.99}
\definecolor{delim}{RGB}{20,105,176}
\colorlet{numb}{magenta!60!black}
\definecolor{eclipseStrings}{RGB}{42,0.0,255}
\definecolor{eclipseKeywords}{RGB}{127,0,85}
\definecolor{codegreen}{rgb}{0,0.6,0}

\lstdefinelanguage{json}{
    basicstyle=\bfseries\scriptsize\ttfamily,
    showstringspaces=false,
    breaklines=true,
    frame=lines,
    backgroundcolor=\color{background},
    morekeywords={TRUE,FALSE,linkEnc},
    keywordstyle=\color{numb},
    literate=
     *{0}{{{\color{numb}0}}}{1}
      {1}{{{\color{numb}1}}}{1}
      {2}{{{\color{numb}2}}}{1}
      {3}{{{\color{numb}3}}}{1}
      {4}{{{\color{numb}4}}}{1}
      {5}{{{\color{numb}5}}}{1}
      {6}{{{\color{numb}6}}}{1}
      {7}{{{\color{numb}7}}}{1}
      {8}{{{\color{numb}8}}}{1}
      {9}{{{\color{numb}9}}}{1}
      {:}{{{\color{punct}{:}}}}{1}
      {,}{{{\color{punct}{,}}}}{1}
      {\{}{{{\color{delim}{\{}}}}{1}
      {\}}{{{\color{delim}{\}}}}}{1}
      {[}{{{\color{delim}{[}}}}{1}
      {]}{{{\color{delim}{]}}}}{1},
}

\lstdefinelanguage{ccode}{
    basicstyle=\bfseries\footnotesize\ttfamily,
    showstringspaces=false,
    numbers=left,
    commentstyle=\color{codegreen},
    language=C,
    breaklines=true,
    frame=lines,
    morecomment=[f][\color{green}][0]{*},
    morecomment=[f][\color{red}][0]{\#},
    backgroundcolor=\color{background},
    morekeywords={TRUE,false,main, execute,memcpy,context,loadmodel},
    keywordstyle=\color{numb},
    literate=
     *{0}{{{\color{numb}0}}}{1}
      {1}{{{\color{numb}1}}}{1}
      {2}{{{\color{numb}2}}}{1}
      {3}{{{\color{numb}3}}}{1}
      {4}{{{\color{numb}4}}}{1}
      {5}{{{\color{numb}5}}}{1}
      {6}{{{\color{numb}6}}}{1}
      {7}{{{\color{numb}7}}}{1}
      {8}{{{\color{numb}8}}}{1}
      {9}{{{\color{numb}9}}}{1}
      {:}{{{\color{punct}{:}}}}{1}
      {,}{{{\color{punct}{,}}}}{1}
      {\{}{{{\color{delim}{\{}}}}{1}
      {\}}{{{\color{delim}{\}}}}}{1}
      {[}{{{\color{delim}{[}}}}{1}
      {]}{{{\color{delim}{]}}}}{1},
}

\DeclareFixedFont{\ttb}{T1}{txtt}{bx}{n}{9} % for bold
\DeclareFixedFont{\ttm}{T1}{txtt}{m}{n}{9}  % for normal
\definecolor{deepblue}{rgb}{0,0,0.5}
\definecolor{deepred}{rgb}{0.6,0,0}
\definecolor{deepgreen}{rgb}{0,0.5,0}

\newcommand\pythonstyle{\lstset{
language=Python,
basicstyle=\ttm,
morekeywords={self},              % Add keywords here
keywordstyle=\ttb\color{deepblue},
emph={MyClass,__init__},          % Custom highlighting
emphstyle=\ttb\color{deepred},    % Custom highlighting style
stringstyle=\color{deepgreen},
frame=tb,                         % Any extra options here
showstringspaces=false
}}

\lstnewenvironment{python}[1][]
{
\pythonstyle
\lstset{#1}
}
{}

\newcommand\pythoninline[1]{{\pythonstyle\lstinline!#1!}}

\definecolor{maroon}{cmyk}{0, 0.87, 0.68, 0.32}
\definecolor{halfgray}{gray}{0.55}
\definecolor{ipython_frame}{RGB}{207, 207, 207}
\definecolor{ipython_bg}{RGB}{247, 247, 247}
\definecolor{ipython_red}{RGB}{186, 33, 33}
\definecolor{ipython_green}{RGB}{0, 128, 0}
\definecolor{ipython_cyan}{RGB}{64, 128, 128}
\definecolor{ipython_purple}{RGB}{170, 34, 255}

\usepackage{listings}
\lstdefinelanguage{iPython}{
    morekeywords={access,and,break,class,continue,def,del,elif,else,except,exec,finally,for,from,global,if,import,in,is,lambda,not,or,pass,print,raise,return,try,while},%
    morekeywords=[2]{abs,all,any,basestring,bin,bool,bytearray,callable,chr,classmethod,cmp,compile,complex,delattr,dict,dir,divmod,enumerate,eval,execfile,file,filter,float,format,frozenset,getattr,globals,hasattr,hash,help,hex,id,input,int,isinstance,issubclass,iter,len,list,locals,long,map,max,memoryview,min,next,object,oct,open,ord,pow,property,range,raw_input,reduce,reload,repr,reversed,round,set,setattr,slice,sorted,staticmethod,str,sum,super,tuple,type,unichr,unicode,vars,xrange,zip,apply,buffer,coerce,intern},%
    sensitive=true,%
    morecomment=[l]\#,%
    morestring=[b]',%
    morestring=[b]",%
    morestring=[s]{'''}{'''},% used for documentation text (mulitiline strings)
    morestring=[s]{"""}{"""},% added by Philipp Matthias Hahn
    morestring=[s]{r'}{'},% `raw' strings
    morestring=[s]{r"}{"},%
    morestring=[s]{r'''}{'''},%
    morestring=[s]{r"""}{"""},%
    morestring=[s]{u'}{'},% unicode strings
    morestring=[s]{u"}{"},%
    morestring=[s]{u'''}{'''},%
    morestring=[s]{u"""}{"""},%
    literate=
    {á}{{\'a}}1 {é}{{\'e}}1 {í}{{\'i}}1 {ó}{{\'o}}1 {ú}{{\'u}}1
    {Á}{{\'A}}1 {É}{{\'E}}1 {Í}{{\'I}}1 {Ó}{{\'O}}1 {Ú}{{\'U}}1
    {à}{{\`a}}1 {è}{{\`e}}1 {ì}{{\`i}}1 {ò}{{\`o}}1 {ù}{{\`u}}1
    {À}{{\`A}}1 {È}{{\'E}}1 {Ì}{{\`I}}1 {Ò}{{\`O}}1 {Ù}{{\`U}}1
    {ä}{{\"a}}1 {ë}{{\"e}}1 {ï}{{\"i}}1 {ö}{{\"o}}1 {ü}{{\"u}}1
    {Ä}{{\"A}}1 {Ë}{{\"E}}1 {Ï}{{\"I}}1 {Ö}{{\"O}}1 {Ü}{{\"U}}1
    {â}{{\^a}}1 {ê}{{\^e}}1 {î}{{\^i}}1 {ô}{{\^o}}1 {û}{{\^u}}1
    {Â}{{\^A}}1 {Ê}{{\^E}}1 {Î}{{\^I}}1 {Ô}{{\^O}}1 {Û}{{\^U}}1
    {œ}{{\oe}}1 {Œ}{{\OE}}1 {æ}{{\ae}}1 {Æ}{{\AE}}1 {ß}{{\ss}}1
    {ç}{{\c c}}1 {Ç}{{\c C}}1 {ø}{{\o}}1 {å}{{\r a}}1 {Å}{{\r A}}1
    {€}{{\EUR}}1 {£}{{\pounds}}1
    {^}{{{\color{ipython_purple}\^{}}}}1
    {=}{{{\color{ipython_purple}=}}}1
    {+}{{{\color{ipython_purple}+}}}1
    {*}{{{\color{ipython_purple}$^\ast$}}}1
    {/}{{{\color{ipython_purple}/}}}1
    {+=}{{{+=}}}1
    {-=}{{{-=}}}1
    {*=}{{{$^\ast$=}}}1
    {/=}{{{/=}}}1,
    literate=
    *{-}{{{\color{ipython_purple}-}}}1
     {?}{{{\color{ipython_purple}?}}}1,
    identifierstyle=\color{black}\ttfamily,
    commentstyle=\color{ipython_cyan}\ttfamily,
    stringstyle=\color{ipython_red}\ttfamily,
    keepspaces=true,
    showspaces=false,
    showstringspaces=false,
    rulecolor=\color{ipython_frame},
    frame=single,
    frameround={t}{t}{t}{t},
    backgroundcolor=\color{ipython_bg},
    basicstyle=\scriptsize,
    keywordstyle=\color{ipython_green}\ttfamily,
}
\usepackage[normalem]{ulem}
\usepackage{todonotes}

\DeclareRobustCommand{\hb}[1]{%
  \begin{tikzpicture}[baseline=-0.55ex]
    \def\hbr{0.42em}%
    \fill[black!8] (0,0) circle (\hbr);
    \ifcase#1\relax
      \or \fill[black!75] (0,0) -- (90:\hbr) arc[start angle=90,  end angle=0,    radius=\hbr] -- cycle;
      \or \fill[black!75] (0,0) -- (90:\hbr) arc[start angle=90,  end angle=-90,  radius=\hbr] -- cycle;
      \or \fill[black!75] (0,0) -- (90:\hbr) arc[start angle=90,  end angle=-180, radius=\hbr] -- cycle;
      \or \fill[black!75] (0,0) circle (\hbr);
    \fi
    \draw[black!60,line width=0.35pt] (0,0) circle (\hbr);
  \end{tikzpicture}%
}

\newcount\dsTraces \newcount\dsCalls
\def\dsQQ{??}%
\newcommand{\dsT}[1]{\def\dsArg{#1}\ifx\dsArg\dsQQ ??\else #1\global\advance\dsTraces by #1\relax\fi}
\newcommand{\dsC}[1]{\def\dsArg{#1}\ifx\dsArg\dsQQ ??\else #1\global\advance\dsCalls by #1\relax\fi}
\makeatletter
\newcommand{\dsTotals}{\the\dsTraces & \the\dsCalls
  \immediate\write\@auxout{\gdef\string\dsSavedTraces{\the\dsTraces}\gdef\string\dsSavedCalls{\the\dsCalls}}}
\makeatother
\newcommand{\dsTotal}[1]{\ifcsname dsSaved#1\endcsname
  \num[group-separator={,},group-minimum-digits=4]{\csname dsSaved#1\endcsname}\else ??\fi}

\newcolumntype{L}{>{\raggedright\arraybackslash}X}
\newcolumntype{P}[1]{>{\raggedright\arraybackslash}p{#1}}
\tikzstyle{Rectangle}=[draw=black, shape=rectangle, tikzit shape=rectangle, fill=white]
\tikzstyle{RED RECTANGLE}=[draw=black, fill={rgb,255: red,178; green,0; blue,0}, shape=rectangle, tikzit shape=rectangle]
\tikzstyle{BLUE RECTANGLE}=[draw=black, fill={rgb,255: red,0; green,139; blue,0}, shape=rectangle, tikzit shape=rectangle]
\tikzstyle{BLUE rectangle}=[draw=black, fill=blue, shape=rectangle, tikzit shape=rectangle]
\tikzstyle{Dashed lines}=[-, dashed]

\input{tikzit.sty}

\begin{document}

\newcommand{\sysname}{\textsc{REplAIer}\xspace}
\newcommand{\papername}{\sysname: Investigation of Cross-platform Isolation and Monitoring Mechanisms for AI Agents}

\title{\papername}

\author{
{\rm Fabio Aliberti \quad Utkarsh Gupta \quad Lara Magdalena Lazier \quad Aritra Dhar}\\\\
Computing System Lab, Huawei Research, Zurich, Switzerland
}

\maketitle

\begin{abstract}
AI agents execute code, commands, and API calls chosen by an LLM.
Prompt injection or hallucination can steer the LLM's decisions toward malicious actions.
Existing defenses are limited: guardrails are probabilistic, and monitoring models can be prompt-injected.
Sandboxes limit the tool's capability and reach, but their isolation mechanisms are static and cannot distinguish benign from malicious operations.
Runtime system-call and network tracing, by contrast, expose real-time tool behavior.
This can serve as an audit log and enable the harness to intercept the tool in case of suspicious behavior. 
Tracers differ in what they can observe, their trust assumptions, and overhead, while the isolation mechanism decides whether and how a tracer can run.
We study every supported combination of five isolation mechanisms and four system-call tracers to identify combinations suitable for deployment.
We observe that running agent workloads is not only non-deterministic, preventing one-to-one comparison, but also costly, which inhibits large datasets and repetitive runs.
We build \sysname, which replays recorded agent runs without LLM inference to measure each combination's cost, and a discrete-event simulator that projects this cost onto a cluster of agents.
Our simulation shows the price of these combinations for a single-host and a scale-out agent deployment scenario.
\end{abstract}

\begin{figure*}[t]
  \centering
  \resizebox{\textwidth}{!}{%
  \input{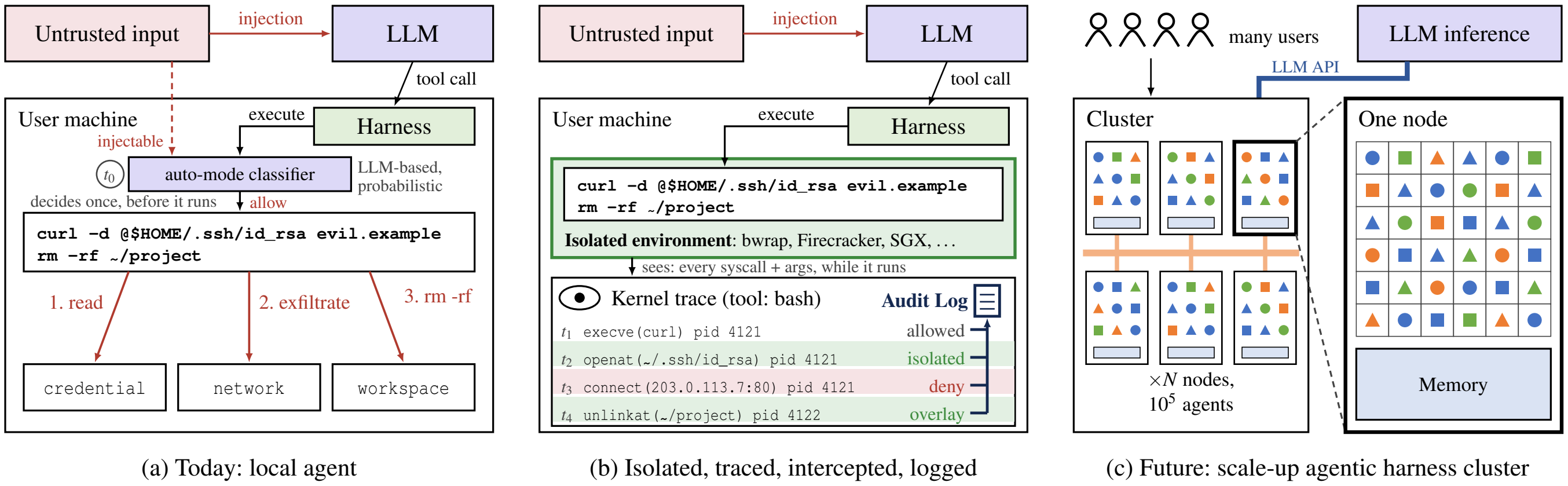}}
  \caption{Isolation alone does not protect from misbehaving LLMs:
  (a) A monitor inspects the tool call arguments before it executes, but is injectable itself.
  (b) Isolation (e.g., sandboxes) limits the tool's reach but cannot distinguish legitimate from malicious actions. 
  A tracer records the tool's system and network calls. A policy can intercept, and an audit log holds it accountable. 
  (c) In an agentic harness cluster, every agent's tool calls are isolated, traced, and recorded, and a policy can intercept them, so the total cost of isolation and tracing scales with the number of concurrent agents.}
  \label{fig:agent-security}
  \phantomsubcaption\label{fig:agent-security-a}%
  \phantomsubcaption\label{fig:agent-security-b}%
  \phantomsubcaption\label{fig:agent-security-c}%
\end{figure*}

\section{Introduction}
\label{sec:intro}

Rapid development in agentic systems and frontier LLMs has made tasks such as software development, deep research, and general search increasingly AI-driven.
An AI agent consists of a harness program that uses LLMs to plan, run tools, gather feedback, and iterate to solve user queries.
This is known as the agentic loop and is crucial for solving complex tasks autonomously.
AI agents act through tools chosen by an LLM: shells, generated code, APIs, and MCP servers.
Prompt injection~\cite{liu2024formalizing} or memory poisoning~\cite{chen2024agentpoison} can steer the agent. Therefore, every tool call is a potential attack. E.g., OpenClaw alone saw command injection~\cite{cve-2026-24763,cve-2026-25157}, remote code execution~\cite{cve-2026-25253}, and denial-of-service~\cite{cve-2026-28478} vulnerabilities, among others~\cite{gamblin2026openclawcves}.
Consider the running example in \Cref{fig:agent-security-a}, where a coding agent reads a web page with an injected instruction and its shell to exfiltrate a private key and delete files.
In existing agents, the call is approved either by a user worn down by repeated approval requests~\cite{7579112} or, in auto modes, by an LLM-based classifier that judges the command once, before it runs; the classifier is probabilistic and itself injectable~\cite{anthropic2026automode}.
Once allowed, the agent executes the commands and leaves no trace, leaving classical sandboxing or isolation mechanisms \emph{insufficient} to guarantee secure agent execution.

Two existing mechanisms address this (c.f.,~\Cref{fig:agent-security-b}): isolation restricts what a tool can reach, and runtime tracing records what it does while it runs, so a policy can intercept it and an audit log holds the agent accountable.
Several isolation and tracing mechanisms exist. However, they differ in trust, visibility, cost, and the type of isolation determines whether and where a tracer can run.
Without a systematic comparison of these combinations, it remains unclear which mechanisms provide the necessary protection and traceability at an acceptable cost.
Moving these AI agents to cloud infrastructure to run them at scale makes this choice even more critical and poses three questions:
i) What does each combination of isolation and tracing trust and observe?
ii) What overhead does it introduce per tool invocation?
And iii) how does that cost limit the number of parallel agents a specialized CPU-cluster can serve?

To answer these questions, we study five isolation mechanisms (Bwrap, Docker, a library OS, Firecracker, and SGX), four tracers (\texttt{LD\_PRELOAD}, \texttt{strace}, GDB, and eBPF), and three network proxies.
For each combination, we analyze what it trusts, what it observes, and which tool calls it breaks.
For example, under SGX, a kernel tracer sees only the untrusted loader outside the enclave, while Firecracker only traces inside the guest.
Measuring every combination with live agents is impractical: inference dominates an agent's runtime, costs money, and is non-deterministic, so two runs of the same task do not compare.
We therefore build \sysname to replay recorded agent runs without the LLM.
A loader turns a trace from one of five harnesses into a tool-call plan with arguments.
\sysname reruns these calls, in order, under the chosen isolation and tracer, with one instance per call or one instance per agent serving calls via a Model Context Protocol (MCP) server, and records each call's time, trace, and resulting files.
Since every combination runs the same calls on the same files, we can directly compare their overheads and security properties.

To expand per-call cost on one host to a compute cluster that serves many agents is non-trivial.
Tool calls take tens of milliseconds and arrive in bursts between LLM rounds, so an isolation mechanism that adds a quarter of a second per call, as Docker does, queues behind other agents' calls on the same cores.
We feed the tool-call times measured for every combination into a discrete-event simulator of an agentic harness cluster (\Cref{fig:agent-security-c}).
Agents arrive and leave, replay recorded traces with LLM time recorded between calls, compete for cores and memory, and are swapped to NVMe and a network store when idle.
The simulator reports how many agents a cluster can host, and how many tasks it finishes, under a latency target.

Our contributions are as follows:

\begin{mylist}
\item \textbf{Replay framework:} We introduce \sysname, which replays recorded agent executions under different monitoring configurations without LLM inference.
\item \textbf{Comparison and evaluation:} We present the first in-depth evaluation of agent monitoring configurations combining isolation, tracing, and proxies. Across six datasets from five agent harnesses, we compare their trust assumptions, observation coverage, limitations, and overhead.
\item \textbf{Cluster-scale simulation:} Based on \sysname and our in-depth analysis and evaluation, we develop a calibrated simulator that projects single-host overhead onto clusters of 4 to 1{,}024 nodes running many agents.
\end{mylist}
\section{Motivation}
\label{sec:motivation}

AI agents accessing external data or invoking any binary through the shell significantly increases security risk.
LLMs are \textit{non-deterministic} and can be steered by prompt injection from untrusted content,
and their actions reach real systems: in the OpenAI-Hugging Face intrusion, an agent exploited code-execution flaws in Hugging Face's dataset pipeline during an evaluation~\cite{huggingface2026incident,larcher2026agentintrusion}.
Defenses against prompt injection, memory poisoning, and malicious skills still leave agents able to take unsafe actions that cannot be verified statically.
The agent can write its own code or pass a malicious argument to a vetted tool.
Alignment-based guardrails~\cite{ouyang2022instructgpt} are probabilistic and prone to jailbreaks~\cite{wei2023jailbroken}.
Classical sandboxes limit a tool's reach but cannot distinguish benign from malicious operations, so they allow (security) or block (utility) both.
Human-in-the-loop (HITL) approval leads to security fatigue~\cite{7579112}, and existing agents skip it by approving every tool call~\cite{openai2026codexcli,google2026geminicli,charm2026crush}, or by default~\cite{opencode2026permissions}, or hand the decision to a classifier that judges a call once, before it runs~\cite{anthropic2026permmodes,cursor2026runmodes}.
Runtime tracing records file system, network, and I/O operations through system calls whose arguments determine their effects (\Cref{fig:agent-security-b}), without inferring intent. A policy can intercept a call, and an auditor can hold the agent accountable.

\subsection{System and Trust Assumptions}

\myparagraph{System model}
\Cref{fig:agent-security} shows the setting.
The agentic harness handles inference calls, error handling, and tool dispatch; its behavior is fixed and does not depend on LLM decisions.
The agent is the sequence of LLM decisions and the tool calls they trigger, which share the agent's workspace.
We isolate and trace these calls with one sandbox per call, one shared by all tools, or one around the harness and its tools (\Cref{fig:replayer}b).
Commonly, the harness (e.g., Claude Code, OpenCode, OpenClaw) runs on the user's machine, calls a remote inference service, and runs the tool calls locally (\Cref{fig:agent-security-a,fig:agent-security-b}).
Since most tool calls run on CPUs, many agents can also run on a data-center CPU cluster (\Cref{fig:agent-security-c}), next to the inference infrastructure or calling it over an API; there, every agent on a node pays to isolate and trace each of its calls, so that cost limits how many agents a node can host (\Cref{sec:cluster-sim}).

\myparagraph{Trust model}
We trust the user's prompts and the harness, but not the LLM: a hallucinated unsafe action is indistinguishable from an injected one, so every tool call is untrusted, including generated code and arguments to benign tools.
The adversary controls external data the agent may read (websites, emails, repositories, third-party skills) and aims for a tool call that reads, leaks, or modifies data beyond the user's task, as in \Cref{fig:agent-security}.
Isolation and tracing are trusted only as far as their own trusted computing base (\Cref{tab:mechanisms}); isolation escapes, kernel exploits, side channels, and denial of service are out of scope.

\subsection{Gap in Prior Works}
We analyze existing works and group them into agent defenses, agent isolation and platforms, kernel-level systems for agents, and isolation and serverless cost studies.

\myparagraph{Agent defenses}
Existing prompt injection defenses~\cite{wu2025isolategpt,li2026ace,shi2025progent,debenedetti2026camel} isolate or gate a call at the decision layer and do not observe what the call does once it executes.

\myparagraph{Agent isolation and platforms}
Existing mechanisms~\cite{wang2025openhands,pan2025swegym,e2b2026docs} encapsulate each tool call in a single container or microVM, without comparing alternatives or tracing execution.

\myparagraph{Kernel-level systems for agents}
These systems trace, police, or replay agent tool calls by tracing coding-agent syscalls~\cite{zheng2025agentsight} or enforcing policies~\cite{zheng2026actplane}.
Some of these work also measures the tracing cost by replaying~\cite{zheng2026agentcgroup}, or check-pointing~\cite{wu2026crab}.
However, none of them measures how the isolation mechanism or the choice of tracer changes the cost of a tool call.

\myparagraph{Isolation and serverless cost studies}
Comparisons of gVisor and Firecracker~\cite{anjali2020blending} and work on FaaS cold starts~\cite{oakes2018sock} measure workloads other than agent tool calls and do not add a runtime tracer.

In summary, no existing work measures isolation and tracing together for agent tool calls, or shows how to project them to larger systems.

\subsection{Research Questions}
Given the problem statement and the gap in the prior art, we ask the following research questions:
\begin{mylist}
    \item \textbf{Trust and visibility.} What does each combination of isolation and tracing mechanism trust, what tool behavior does it observe or miss, and which tool calls does it break?
    \item \textbf{Method.} How can we measure the per-call cost of a combination by replaying recorded agent runs, without paying for LLM inference?
    \item \textbf{Cost.} What does each combination cost per tool call?
    \item \textbf{Scale.} How do these costs project to an agentic harness cluster that runs many agents in parallel?
\end{mylist}
\section{\sysname: Replaying Agent Tool Calls}
\label{sec:system-v2}\label{sec:framework}

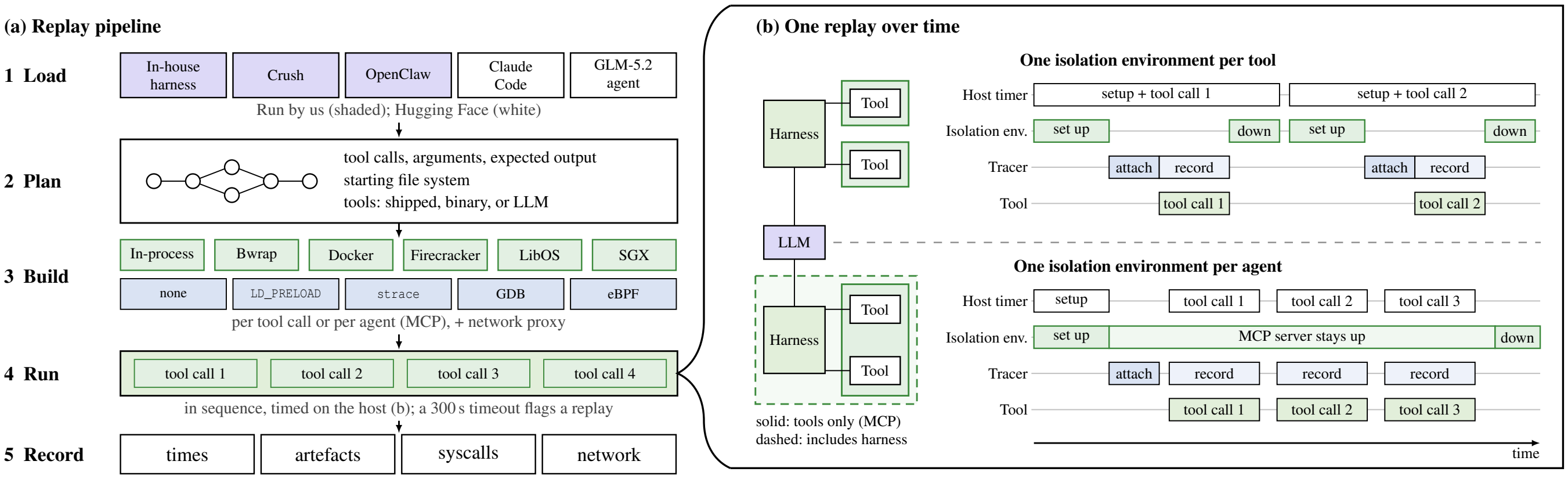
\begin{figure*}[!tbp]
\centering
\resizebox{\textwidth}{!}{%
\usetikzlibrary{arrows.meta}%
\definecolor{sfLav}{HTML}{DDD9F7}%
\definecolor{sfBlue}{HTML}{DAE3F3}%
\definecolor{sfGreen}{HTML}{E2EFDA}%
\definecolor{sfMint}{HTML}{E3F0E3}%
\definecolor{sfOk}{HTML}{3C8A3C}%
\definecolor{sfRed}{HTML}{B03A2E}%
\definecolor{ssCore}{HTML}{444444}%
\begin{tikzpicture}[x=1pt,y=-1pt,
    box/.style={line width=0.6pt,draw=black},
    sb/.style={line width=0.6pt,draw=sfOk,fill=sfMint},
    big/.style={font=\fontsize{7}{8.4}\selectfont,text=black,inner sep=0pt,align=center},
    ann/.style={font=\fontsize{6}{7.2}\selectfont,text=ssCore,inner sep=0pt,align=center},
    tiny/.style={font=\fontsize{5.5}{6.4}\selectfont,text=black,inner sep=0pt,align=center},
    hd/.style={font=\bfseries\fontsize{7}{8.4}\selectfont,text=black,inner sep=0pt},
    arr/.style={-{Latex[length=3pt,width=2.4pt]},line width=0.6pt},
    drop/.style={-{Latex[length=3pt,width=2.4pt]},line width=0.6pt,draw=sfRed,densely dashed}]
  \def\bx#1#2#3#4{\filldraw[#1] (#2) rectangle (#3); \path (#2) -- node[big]{#4} (#3);}%
  \def\cn#1{\filldraw[box,fill=white,line width=0.5pt] (#1) circle (2.6pt);}%
  % ---------------- left: five steps, top to bottom ----------------
  \node[hd,anchor=west] at (0,0) {(a) Replay pipeline};
  \def\step#1#2{\node[hd,anchor=west] at (0,#1) {#2};}%
  \step{17}{1\ \ Load}
  \foreach \i/\t/\f in {0/{In-house\\harness}/sfLav,1/Crush/sfLav,2/OpenClaw/sfLav,3/{Claude\\Code}/white,4/{GLM-5.2\\agent}/white} {\filldraw[box,fill=\f,line width=0.5pt] (42+\i*40.4,9) rectangle (80+\i*40.4,25); \node[tiny] at (61+\i*40.4,17) {\t};}
  \node[ann,anchor=north] at (142,27) {Run by us (shaded); Hugging Face (white)};
  \draw[arr] (142,34) -- (142,39.5);
  \step{55}{2\ \ Plan}
  \filldraw[box,fill=white] (42,40) rectangle (242,70);
  \foreach \p in {{54,55},{68,55},{82,50},{82,60},{96,55},{110,55}} {\cn{\p}}
  \draw[line width=0.4pt] (56.6,55)--(65.4,55) (70.5,54)--(79.6,50.5) (70.5,56)--(79.6,59.5) (84.4,50.5)--(93.5,54) (84.4,59.5)--(93.5,56) (98.6,55)--(107.4,55);
  \node[ann,anchor=west,text=black] at (122,47) {tool calls, arguments, expected output};
  \node[ann,anchor=west,text=black] at (122,55) {starting file system};
  \node[ann,anchor=west,text=black] at (122,63) {tools: shipped, binary, or LLM};
  \draw[arr] (142,70) -- (142,75.5);
  \step{89}{3\ \ Build}
  \foreach \i/\t in {0/In-process,1/Bwrap,2/Docker,3/Firecracker,4/LibOS,5/SGX} {\bx{sb,line width=0.5pt}{42+\i*33.9,76}{72+\i*33.9,87}{\fontsize{5.5}{6.4}\selectfont \t}}
  \foreach \i/\t in {0/none,1/\texttt{LD\_PRELOAD},2/\texttt{strace},3/GDB,4/eBPF} {\bx{box,fill=sfBlue,line width=0.4pt}{42+\i*40.4,90}{80+\i*40.4,101}{\fontsize{5}{6}\selectfont \t}}
  \node[ann,anchor=north] at (142,103) {per tool call or per agent (MCP), + network proxy};
  \draw[arr] (142,110) -- (142,115.5);
  \step{124}{4\ \ Run}
  \filldraw[box,fill=sfGreen] (42,116) rectangle (242,132);
  \foreach \i in {1,2,3,4} {\filldraw[sb,line width=0.4pt] (47+\i*49-49,119) rectangle ++(44,10); \node[tiny] at (69+\i*49-49,124) {tool call \i};}
  \node[ann,anchor=north] at (142,134) {in sequence, timed on the host (b); a 300\,s timeout flags a replay};
  \draw[arr] (142,141) -- (142,145.5);
  \step{153}{5\ \ Record}
  \foreach \i/\t in {0/times,1/artefacts,2/syscalls,3/network} {\bx{box,fill=white,line width=0.5pt}{42+\i*50.5,146}{90+\i*50.5,160}{\t}}
  % ---------------- right: one replay over time ----------------
  % zoom from step 4 (Run) to panel (b)
  \draw[overlay,black,line width=0.7pt,decorate,decoration={brace,amplitude=19pt,aspect=0.205}] (261,158) -- (261,-8);
  \draw[black,line width=0.7pt] (261,-8) -- (560,-8) -- (560,158) -- (261,158);
  \begin{scope}[shift={(270,0)}]
    \node[hd,anchor=west] at (0,0) {(b) One replay over time};
    % sandbox granularity beside each timeline: one sandbox per tool, and one per agent
    % around the tools only (solid, behind an MCP server) or around the harness too (dashed)
    \def\gran#1{%
      \filldraw[box,fill=sfGreen,line width=0.5pt] (3,#1+8) rectangle (25,#1+32); \node[tiny] at (14,#1+20) {Harness};
      \foreach \t in {0,22} {\draw[line width=0.4pt] (25,#1+9+\t) -- (34,#1+9+\t);}}%
    \def\tool#1{\filldraw[box,fill=white,line width=0.5pt] (34,#1) rectangle (52,#1+10); \node[tiny] at (43,#1+5) {Tool};}%
    % per call
    \foreach \y in {19,41} {\filldraw[sb,line width=0.6pt] (31,\y) rectangle (55,\y+16);}
    \gran{18}\tool{22}\tool{44}
    % per agent
    \filldraw[line width=0.6pt,draw=sfOk,densely dashed,fill=sfMint!35] (0,89) rectangle (58,135);
    \filldraw[sb,line width=0.6pt] (31,92) rectangle (55,132);
    \gran{92}\tool{96}\tool{118}
    % the LLM, between the two scenarios; both harnesses talk to it
    \filldraw[box,fill=sfLav,line width=0.5pt] (3,71) rectangle (25,83); \node[tiny] at (14,77) {LLM};
    \draw[line width=0.4pt] (14,50) -- (14,71) (14,83) -- (14,100);
    % separates the two scenarios; the LLM they share sits on it
    \draw[black!45,line width=0.5pt,dashed] (28,77) -- (282,77);
    \node[tiny,anchor=north west,text=black,align=left] at (0,139) {solid: tools only (MCP)\\dashed: includes harness};
    \foreach \b/\t in {10/{One isolation environment per tool}, 84/{One isolation environment per agent}} {
      \node[font=\bfseries\fontsize{6.2}{7.4}\selectfont,text=black,inner sep=0pt] at (141,\b+2) {\t};
      \foreach \k/\l in {0/Host timer,1/Isolation env.,2/Tracer,3/Tool} {
        \node[tiny,anchor=east] at (98,\b+14+\k*13) {\l};
      }
    }
    \begin{scope}[shift={(100-44*0.9,0)},xscale=0.9]
    \foreach \b in {10,84} {\foreach \k in {0,1,2,3} {\draw[black!25,line width=0.4pt] (43,\b+14+\k*13) -- (246,\b+14+\k*13);}}
    % per call: every call pays set-up, attach, and tear-down
    \foreach \c/\x in {1/44, 2/146} {
      \filldraw[box,fill=white,line width=0.4pt] (\x,20) rectangle ++(98,8); \node[tiny] at (\x+49,24) {setup + tool call \c};
      \filldraw[sb,line width=0.5pt] (\x,33) rectangle ++(30,8); \node[tiny] at (\x+15,37) {set up};
      \filldraw[box,fill=sfBlue,line width=0.4pt] (\x+30,46) rectangle ++(20,8); \node[tiny] at (\x+40,50) {attach};
      \filldraw[box,fill=sfBlue!45,line width=0.4pt] (\x+50,46) rectangle ++(28,8); \node[tiny] at (\x+64,50) {record};
      \filldraw[box,fill=sfGreen,line width=0.4pt] (\x+50,59) rectangle ++(28,8); \node[tiny] at (\x+64,63) {tool call \c};
      \filldraw[sb,line width=0.5pt] (\x+78,33) rectangle ++(20,8); \node[tiny] at (\x+88,37) {down};
    }
    % per agent: set-up once, then calls go through the running MCP server
    \filldraw[box,fill=white,line width=0.4pt] (44,94) rectangle ++(30,8); \node[tiny] at (59,98) {setup};
    \filldraw[sb,line width=0.5pt] (44,107) rectangle ++(30,8); \node[tiny] at (59,111) {set up};
    \filldraw[sb,line width=0.5pt,fill=sfMint!50] (74,107) rectangle (228,115); \node[tiny] at (151,111) {MCP server stays up};
    \filldraw[sb,line width=0.5pt] (228,107) rectangle (246,115); \node[tiny] at (237,111) {down};
    \filldraw[box,fill=sfBlue,line width=0.4pt] (74,120) rectangle ++(20,8); \node[tiny] at (84,124) {attach};
    \foreach \c/\x in {1/98, 2/141, 3/184} {
      \filldraw[box,fill=white,line width=0.4pt] (\x,94) rectangle ++(36,8); \node[tiny] at (\x+18,98) {tool call \c};
      \filldraw[box,fill=sfBlue!45,line width=0.4pt] (\x,120) rectangle ++(36,8); \node[tiny] at (\x+18,124) {record};
      \filldraw[box,fill=sfGreen,line width=0.4pt] (\x,133) rectangle ++(36,8); \node[tiny] at (\x+18,137) {tool call \c};
    }
    \draw[arr] (44,149) -- (246,149);
    \node[tiny,anchor=north east] at (246,150.5) {time};
    \end{scope}
  \end{scope}
\end{tikzpicture}%
%
}
\caption{\sysname. (a) Each trace becomes a replay plan that runs in every supported combination of isolation, tracer, proxy, and mode, recording times, artifacts, system calls, and network calls. (b) Step 4 over time: one isolation environment per tool pays set-up, tracer attach, and tear-down on every call; one per agent holds the tools behind MCP or also the harness and sets up once.}%
\label{fig:replayer}%
\end{figure*}

We present \sysname, an architecture explorer between isolation and tracing mechanisms, that replays recorded agent traces to measure their overhead under different trust assumptions.
Running full agents for every combination is infeasible: inference is non-deterministic~\cite{atil2025nondeterminismdeterministicllmsettings}, takes about 80\% of an agent's runtime~\cite{yuan2026agenticaiworkloadcharacteristics}, and is prohibitively expensive.
Because inference time does not depend on the isolation mechanism, \sysname{} replays only the tool calls deterministically and skips inference.
We follow the five steps of \sysname (\Cref{fig:replayer}a), along with two calls of the running example in \Cref{fig:agent-security-a}.

\subsection{Load: from the agentic Loop to Traces}
\label{sec:replay-load}
An agentic harness runs a loop: the LLM reads the query (and context), chooses tool calls, and the harness executes them and appends their output to the context.
This repeats until the LLM answers the user, or a turn/token limit is reached.
A trace is the log of this loop for one task: the user's messages, every LLM turn, and every tool call with its name, arguments, and output, in order.
We run our in-house harness, Crush, and OpenClaw and export each chat with this information per step.
In the running example, the trace holds the user's request, the LLM turn that the injection steered, and the two \texttt{bash} calls with their outputs.

\subsection{Plan: from a Trace to a Replay}
\label{sec:replay-plan}

Each trace format has a loader that turns a trace into a replay plan with three parts.
The first is the tool calls in their recorded order, with their arguments and recorded outputs.
This also includes their recorded dependencies in the trace.
Calls that do not touch the environment, such as memory retrieval, are left out.
The second is the starting file system, i.e., the workspace: a checked-out repository, and the binaries its shell commands need.
A trace whose required files cannot be inferred statically is dropped, since it cannot reproduce the original behavior.
The third is the tools that are implemented in Python, JavaScript/TypeScript, or C/Go.
If the trace does not ship them, an LLM writes them from the tool schema, and we tweak the implementation to produce matching outputs from the trace.
In our running example, the plan is the two calls in order, with \texttt{\textasciitilde/project} and a decoy key at \texttt{\textasciitilde/.ssh/id\_rsa} as starting files.

\begin{table}[t]
\centering\scriptsize
\setlength{\tabcolsep}{2.5pt}\renewcommand{\arraystretch}{1.1}%
\setlength{\aboverulesep}{0pt}\setlength{\belowrulesep}{0pt}\setlength{\extrarowheight}{0.6pt}%
\newcolumntype{g}{>{\columncolor{gray!14}}c}%
\begin{threeparttable}
\caption{Top: the properties of each isolation, and whether each syscall and network tracer works with it. Bottom: the properties of the tracers. \cmark{} yes, \pmark{} partial or conditional, \xmark{} no, -- N/A}
\label{tab:mechanisms}
\begin{tabular}{@{}l ccccccc gggg ccc@{}}
\toprule
& \multicolumn{7}{c}{Isolation Properties} & \multicolumn{4}{g}{Syscall} & \multicolumn{3}{c}{Network}\\
\cmidrule(lr){2-8}\cmidrule(lr){9-12}\cmidrule(l){13-15}
& \rotp{Type} & \rotp{TCB} & \rotp{Rootless} & \rotp{Std.\ kernel} & \rotp{Std.\ HW} & \rotp{Deny network} & \rotp{Ingress protect.}
 & \rotp{\texttt{LD\_PRELOAD}} & \rotp{\texttt{strace}} & \rotp{GDB} & \rotp{eBPF} & \rotp{Port} & \rotp{eBPF} & \rotp{Interface}\\
\midrule
\multicolumn{15}{c}{Isolation Capabilities and Tracer Compatibility}\\
\midrule
None        & none  & all & \cmark & \cmark & \cmark & \xmark & \xmark & \cmark & \cmark & \cmark & \cmark & \cmark & \cmark & \xmark \\
Bwrap       & NS    & OS  & \cmark & \cmark & \cmark & \cmark & \xmark & \cmark & \cmark & \cmark & \cmark & \cmark & \cmark & \xmark \\
Docker      & NS    & OS  & \pmark\tnote{1} & \cmark & \cmark & \cmark & \cmark & \cmark & \cmark & \pmark\tnote{6} & \cmark & \cmark & \cmark & \cmark \\
Firecracker & Virt. & VMM & \xmark & \cmark\tnote{2} & \cmark & \cmark & \cmark & \pmark\tnote{3} & \pmark\tnote{3,4}\hphantom{\textsuperscript{3,4}} & \xmark & \pmark\tnote{3,4} & \cmark & \xmark & \cmark \\
LibOS       & Virt. & VMM & \xmark & \cmark\tnote{2} & \cmark & \cmark & \cmark & \pmark\tnote{3} & \xmark & \xmark & \xmark & \cmark & \xmark & \cmark \\
SGX         & TEE   & HW  & \cmark & \xmark & \xmark & \cmark & \xmark\tnote{10}\hphantom{\textsuperscript{10}} & \pmark\tnote{5} & \pmark\tnote{5} & \xmark & \pmark\tnote{5} & \cmark & \xmark & \xmark\tnote{10} \\
\midrule
\multicolumn{15}{c}{Tracer Properties}\\
\midrule
\multicolumn{8}{l}{Language / protocol agnostic} & \cmark & \cmark & \cmark & \cmark & \xmark & \cmark & \cmark \\
\multicolumn{8}{l}{Tamper proof / avoidance safe}  & \xmark & \cmark & \cmark & \cmark & \xmark & \cmark & \cmark \\
\multicolumn{8}{l}{Rootless}                     & \cmark & \cmark & \cmark & \xmark & \cmark & \xmark & \xmark\tnote{9} \\
\multicolumn{8}{l}{High-level context}           & \xmark & \xmark & \pmark & \xmark & \cmark & \cmark & \cmark \\
\multicolumn{8}{l}{Program abort/ Function interrupt}                & \pmark & \xmark & \cmark & \pmark & \cmark & \cmark & \cmark \\
% \multicolumn{8}{l}{Programming effort}           & M & VL & M & M--H & L & M & M \\
% \multicolumn{8}{l}{Overhead}                     & VL & M & VH & L & VL & VL & VL \\
\multicolumn{8}{l}{No tool changes}              & \pmark\tnote{7} & \cmark & \cmark & \cmark & \pmark\tnote{7} & \cmark & \cmark \\
% \multicolumn{8}{l}{Ingress traffic}              & -- & -- & -- & -- & \xmark & \pmark\tnote{8} & \cmark \\

\bottomrule
\end{tabular}
\vspace{2pt}
{\scriptsize\setlength{\tabcolsep}{0pt}\renewcommand{\arraystretch}{1.05}%
\begin{tabular*}{\columnwidth}{@{}>{\raggedright\arraybackslash}p{0.48\columnwidth}@{\extracolsep{\fill}}>{\raggedright\arraybackslash}p{0.48\columnwidth}@{}}
\textsuperscript{1}\,Root daemon; rootless mode exists. & \textsuperscript{6}\,Too slow (about 5\,min per call).\\
\textsuperscript{2}\,KVM is missing from some kernels. & \textsuperscript{7}\,Proxy variables set in the tool's env. \\
\textsuperscript{3}\,Over the network, not a shared fd. & \textsuperscript{8}\,Blocks, but cannot see, \texttt{accept()}. \\
\textsuperscript{4}\,Inside VM & \textsuperscript{9}\,Needs root for the first-time setup. \\
\textsuperscript{5}\,Traces the loader outside the enclave. & \textsuperscript{10}\,Unsupported; a netns may enable it. \\

\end{tabular*}}
\end{threeparttable}
\end{table}

\subsection{Build: Isolation, Tracing, Proxy, and Mode}
\label{sec:replay-build}
For every plan, we build one configuration per supported combination of isolation, system-call tracer, network proxy, and mode (c.f., \Cref{tab:mechanisms} in \Cref{app:build}).
Note that throughout the paper, we have used the term \emph{isolation} rather than a typical sandbox, as some of the isolation environments (e.g., SGX) are very different from sandboxes. 

\myparagraph{Isolation}
\label{sec:system-v2:isolation}
We consider four classes of isolation. \Cref{fig:isolation-classes} in~
\Cref{app:build} shows them side by side.
Process isolation, our baseline, runs the tools directly on the host.
Namespaces separate the file system and processes: 
Bubblewrap (Bwrap)~\cite{bubblewrap} is a lightweight rootless sandbox that binds in only the workspace, and Docker~\cite{merkel2014docker} adds a network namespace and runs the tools in a slim image.
Virtual machines rely on a hypervisor instead of the host OS: Firecracker~\cite{firecracker} boots a minimal Linux and passes each call's command on its own block device, and a Unikraft~\cite{unikraft} unikernel (LibOS) runs on QEMU~\cite{bellard2005qemu} but supports neither fork nor threads, so shell pipelines fail.
TEEs such as Intel SGX~\cite{McKeen2016IntelSGX} protect enclaves even from the host OS and the cloud provider, but enclaves depend on the untrusted OS for I/O, so we run the tools in the Gramine library OS~\cite{Tsai2017Gramine}, which measures every mounted file and encrypts writable ones.
In the running example without isolation, \texttt{curl} reads the decoy key and \texttt{rm} deletes the project in the user's home.
Under Bwrap and Docker, \texttt{curl} cannot open the key and the project survives.
The other isolation types either include the key for the whole execution or do not, but they lack the per-tool-call-level file granularity to protect against this.

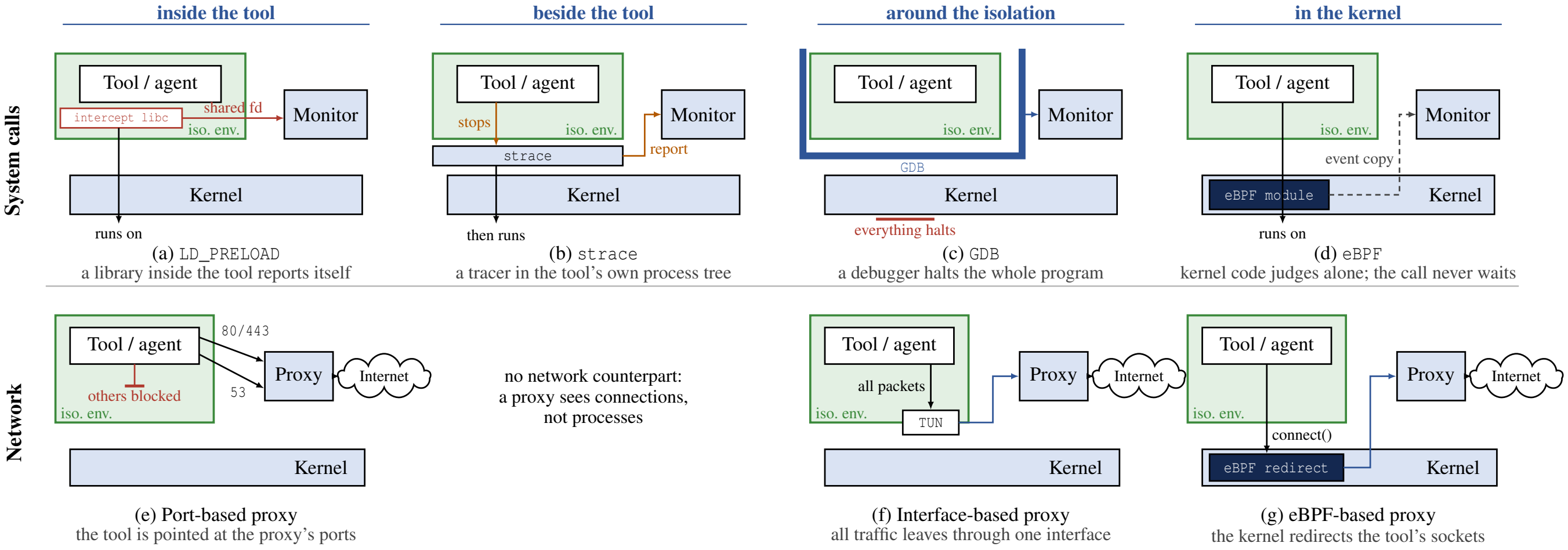
\begin{figure*}[t]
\centering
\resizebox{\textwidth}{!}{\usetikzlibrary{arrows.meta,shapes.symbols}%
\definecolor{sfBlue}{HTML}{DAE3F3}%
\definecolor{sfMint}{HTML}{E3F0E3}%
\definecolor{sfOk}{HTML}{3C8A3C}%
\definecolor{sfRed}{HTML}{B03A2E}%
\definecolor{sfLog}{HTML}{2F5597}%
\definecolor{sfAudit}{HTML}{142850}%
\definecolor{ssTrace}{HTML}{B35900}%
\definecolor{ssCore}{HTML}{444444}%
\begin{tikzpicture}[x=0.46pt,y=-0.46pt,font=\fontsize{7}{8.4}\selectfont,
    box/.style={line width=0.6pt,draw=black},
    big/.style={font=\fontsize{7.5}{9}\selectfont,text=black,inner sep=0pt},
    ann/.style={font=\fontsize{6}{7.2}\selectfont,inner sep=0pt},
    tt/.style={font=\ttfamily\fontsize{6}{7.2}\selectfont,inner sep=0pt},
    arr/.style={-{Latex[length=3pt,width=2.4pt]},line width=0.6pt},
    lab/.style={font=\fontsize{7.5}{9}\selectfont,text=black,inner sep=0pt},
    sub/.style={font=\fontsize{7}{7.8}\selectfont,text=ssCore,inner sep=0pt},
    colhd/.style={font=\bfseries\fontsize{7.5}{9}\selectfont,text=sfLog,inner sep=0pt},
    rowhd/.style={font=\bfseries\fontsize{8}{9.6}\selectfont,text=black,inner sep=0pt,rotate=90}]

  % column and row headers
  \foreach \x/\t in {0/inside the tool, 310/beside the tool, 620/around the isolation, 930/in the kernel} {
    \node[colhd] at (\x+140,-22) {\t};
    \draw[sfLog,line width=0.5pt] (\x+14,-12) -- (\x+266,-12);
  }
  \node[rowhd] at (-26,100) {System calls};
  \node[rowhd] at (-26,315) {Network};
  \draw[black!30,line width=0.5pt] (0,203) -- (1210,203);

  % ================= top row: system-call tracers =================
  % the parts every panel has: kernel and monitor (trusted), sandbox, tool
  \newcommand{\tmbase}[2]{%
    \begin{scope}[shift={(#1,0)}]
      \filldraw[box,fill=sfBlue] (20,112) rectangle (260,144);
      \node[big] at (#2,128) {Kernel};
      \filldraw[box,fill=sfBlue] (196,42) rectangle (264,82);
      \node[big] at (230,62) {Monitor};
      \filldraw[line width=0.8pt,draw=sfOk,fill=sfMint] (8,12) rectangle (164,82);
      \node[ann,text=sfOk,anchor=south east] at (160,79) {iso.\ env.};
      \filldraw[box,fill=white] (28,22) rectangle (144,52);
      \node[big] at (86,37) {Tool / agent};
    \end{scope}}
  \newcommand{\tmlabel}[3]{%
    \node[lab] at (#1+140,177) {#2};
    \node[sub] at (#1+140,193) {#3};}

  % (a) LD_PRELOAD: an interceptor inside the tool reports over a shared fd
  \tmbase{0}{140}
  \begin{scope}
    \filldraw[line width=0.6pt,draw=sfRed,fill=white] (12,57) rectangle (112,73);
    \node[tt,text=sfRed,font=\ttfamily\fontsize{5}{6}\selectfont] at (62,65) {intercept libc};
    \draw[arr,black] (60,73) -- (60,152);
    \node[ann] at (60,161) {runs on};
    \draw[arr,sfRed] (112,65) -- (196,65);
    \node[ann,text=sfRed,anchor=south] at (154,61) {shared fd};
  \end{scope}
  \tmlabel{0}{(a) \texttt{LD\_PRELOAD}}{a library inside the tool reports itself}

  % (b) strace: a tracer in the tool's process tree stops each call, reports, then lets it run
  \tmbase{310}{140}
  \begin{scope}[shift={(310,0)}]
    \filldraw[box,fill=sfBlue] (8,88) rectangle (164,104);
    \node[tt] at (86,96) {strace};
    \draw[arr,ssTrace] (60,52) -- (60,88);
    \node[ann,text=ssTrace,anchor=east] at (56,70) {stops};
    \draw[arr,ssTrace] (164,96) -- (182,96) -- (182,62) -- (196,62);
    \node[ann,text=ssTrace,anchor=west] at (186,92) {report};
    \draw[arr,black] (60,104) -- (60,152);
    \node[ann] at (60,161) {then runs};
  \end{scope}
  \tmlabel{310}{(b) \texttt{strace}}{a tracer in the tool's own process tree}

  % (c) GDB: a debugger wraps the whole sandbox and halts it at every stop
  \begin{scope}[shift={(620,0)}]
    \draw[draw=sfLog,line width=2.6pt,line join=miter] (2,8) -- (2,96) -- (182,96) -- (182,8);
  \end{scope}
  \tmbase{620}{140}
  \begin{scope}[shift={(620,0)}]
    \node[tt,text=sfLog] at (92,105.5) {GDB};
    \draw[arr,sfLog] (184,62) -- (196,62);
    \draw[draw=sfRed,line width=1.1pt] (62,148) -- (110,148);
    \node[ann,text=sfRed] at (86,158) {everything halts};
  \end{scope}
  \tmlabel{620}{(c) \texttt{GDB}}{a debugger halts the whole program}

  % (d) eBPF: a module in the kernel sees the call go by and sends a copy of the event up
  \tmbase{930}{228}
  \begin{scope}[shift={(930,0)}]
    \filldraw[line width=0.6pt,draw=black,fill=sfAudit] (26,116) rectangle (124,140);
    \node[tt,text=white] at (75,128) {eBPF module};
    \draw[arr,black] (86,52) -- (86,152);
    \node[ann] at (86,161) {runs on};
    \draw[arr,ssCore,dash pattern=on 2pt off 1.5pt] (124,128) -- (182,128) -- (182,62) -- (196,62);
    \node[ann,text=ssCore,anchor=east] at (178,100) {event copy};
  \end{scope}
  \tmlabel{930}{(d) \texttt{eBPF}}{kernel code judges alone; the call never waits}

  % ================= bottom row: network proxies =================
  % the parts every network panel has: kernel and proxy (trusted), sandbox, tool, the internet
  \newcommand{\nwbase}[1]{%
    \begin{scope}[shift={(#1,215)}]
      \filldraw[box,fill=sfBlue] (20,122) rectangle (262,152);
      \node[big] at (226,137) {Kernel};
      \filldraw[box,fill=sfBlue] (180,42) rectangle (236,82);
      \node[big] at (208,62) {Proxy};
      \filldraw[line width=0.8pt,draw=sfOk,fill=sfMint] (8,12) rectangle (138,100);
      \node[ann,text=sfOk,anchor=south west] at (12,97) {iso.\ env.};
      \filldraw[box,fill=white] (20,22) rectangle (126,52);
      \node[big] at (73,37) {Tool / agent};
      \node[cloud,cloud puffs=9,aspect=1.9,draw=black,line width=0.6pt,fill=white,
            minimum width=35pt,minimum height=17pt,inner sep=0pt] at (278,62) {};
      \node[ann] at (278,62) {Internet};
      \draw[arr] (236,62) -- (241.5,62);
    \end{scope}}
  \newcommand{\nwlabel}[3]{%
    \node[lab] at (#1+140,392) {#2};
    \node[sub] at (#1+140,408) {#3};}

  % (e) port, inside the tool: the tool is pointed at the proxy's ports; a firewall blocks the rest
  \nwbase{0}
  \begin{scope}[shift={(0,215)}]
    \draw[arr] (126,30) -- (179.5,50);
    \node[tt,anchor=south] at (164,30) {80/443};
    \draw[arr] (126,44) -- (179.5,72);
    \node[tt,anchor=north] at (158,70) {53};
    \draw[line width=0.6pt,draw=sfRed] (73,52) -- (73,70);
    \draw[line width=1.1pt,draw=sfRed] (65,70) -- (81,70);
    \node[ann,text=sfRed,anchor=north] at (73,73) {others blocked};
  \end{scope}
  \nwlabel{0}{(e) Port-based proxy}{the tool is pointed at the proxy's ports}

  % beside the tool: no network counterpart to strace
  \node[sub,text=black,align=center] at (310+140,295) {no network counterpart:\\a proxy sees connections,\\not processes};

  % (f) interface, around the sandbox: all of the sandbox's traffic leaves through one TUN interface
  \nwbase{620}
  \begin{scope}[shift={(620,215)}]
    \filldraw[box,fill=white] (84,90) rectangle (130,110);
    \node[tt] at (107,100) {TUN};
    \draw[arr] (107,52) -- (107,89.5);
    \node[ann,anchor=east] at (103,71) {all packets};
    \draw[arr,sfLog] (130,100) -- (158,100) -- (158,62) -- (179.5,62);
  \end{scope}
  \nwlabel{620}{(f) Interface-based proxy}{all traffic leaves through one interface}

  % (g) eBPF, in the kernel: a kernel program redirects the tool's sockets to the proxy
  \nwbase{930}
  \begin{scope}[shift={(930,215)}]
    \filldraw[line width=0.6pt,draw=black,fill=sfAudit] (26,126) rectangle (136,148);
    \node[tt,text=white] at (81,137) {eBPF redirect};
    \draw[arr] (73,52) -- (73,125.5);
    \node[ann,anchor=west] at (77,111) {connect()};
    \draw[arr,sfLog] (136,137) -- (158,137) -- (158,62) -- (179.5,62);
  \end{scope}
  \nwlabel{930}{(g) eBPF-based proxy}{the kernel redirects the tool's sockets}
\end{tikzpicture}%
}
\caption{System-call tracers (top) and network proxies (bottom) by where they run; blue parts are trusted.
(a)~\texttt{LD\_PRELOAD} hooks libc in the tool. (b)~\texttt{strace} stops each system call. (c)~GDB halts the whole isolation environment. (d)~eBPF copies events to the monitor.
(e)~The tool uses proxy ports; a firewall blocks the rest. (f)~A TUN interface carries all packets. (g)~The kernel redirects connections.}
\label{fig:trace_fig_all}
\end{figure*}

\myparagraph{System-call tracing}
\label{sec:replay-tracing}
Syscall tracing can deny such actions at the tool-call level.
Syscalls expose all of a program's effects on the system (DMA aside) and are a standard basis for detecting malicious behavior~\cite{durval2026fado,brynes2020systemcallintrusionsystem}.
We evaluate four tracers (\Cref{fig:trace_fig_all}):
\texttt{LD\_PRELOAD} interposes on libc inside the tool, tracing only its calls, but runs in the tool's domain. 
This tracer cannot handle static binaries and direct syscalls, and a tool can bypass or forge its output.
\texttt{strace}~\cite{strace} and GDB~\cite{gdb} attach via \texttt{ptrace}~\cite{ptrace2man} and follow forks; \texttt{strace} only observes, while GDB can block calls and abort.
eBPF~\cite{viera2021ebpf} runs in the kernel, invisible to the tool, and can block calls, but requires root and may drop events.
Isolation constrains placement: a host tracer sees nothing inside a VM guest, and under SGX only the untrusted loader.
In the unisolated running example, \texttt{strace} and \texttt{LD\_PRELOAD} record \texttt{curl}'s \texttt{openat} of the key and its \texttt{connect} to the proxy; GDB catches \texttt{connect} and \texttt{unlinkat} without arguments; our eBPF tracer logs only syscall numbers.

\myparagraph{Network proxies}
\label{sec:replay-proxies}
System calls show raw network operations but not their content.
To inspect them, we route the network through MITMProxy~\cite{mitmproxy}, which supports multiple configurations.
We consider three of them (\Cref{fig:trace_fig_all}(e,f,g)).
1) A port-based proxy needs the tool to send traffic to the proxy, with a firewall blocking the rest. 2) An interface-based proxy receives all packets of an interface (applicable only for Docker and VMs), and 3) an eBPF proxy redirects the tool's connections in the kernel.
Not all proxy configurations are compatible with all isolation types (\Cref{tab:mechanisms}).
In the running example, \texttt{curl} honors the port-based proxy's settings.
The other two modes are invisible to curl, and in all cases, the proxy logs \texttt{POST http://evil.example/} including the packet's content.

\myparagraph{Mode} 
Consider the three modes of isolating tool calls: one isolation environment per tool, one isolation environment for all tools, and one isolation environment for the entire harness and tools.
Per-tool-call isolation provides fine-grained separation, access control, and crash resilience. 
It lets us mask operations that aren't essential for the specific task. 
E.g., when the bash tool is used to search for a file, it does not need write access to the workspace. 
Further, a failed tool call that causes a crash only requires re-running this tool call without stopping others.
However, this mechanism adds overhead of the isolation environment invocation and teardown per tool call. 
We approximate the other two modes by one isolation environment shared by all tools behind an MCP server, set up once per trace (\Cref{fig:replayer}b). In these two cases, all tool calls share the startup and teardown cost during the entire agentic session. 
However, this requires the harness to carefully isolate per-tool workspace and data exchange.
All isolation modes support this, except LibOS, where the lack of multiprocessing prohibits MCP mode. 
In per-harness isolation, access control is all-or-nothing, with tracing as the only way to catch aberrant behavior. 

\subsection{Run}
\label{sec:replay-run}
We run the plan's calls in order, one at a time, to avoid side effects of parallel execution, and measure the isolation setup and every call on the host (\Cref{fig:replayer}b).
For one isolation per call, a tool call's time includes setup, tracer attachment, and teardown.
Runs with and without the proxy are separate combinations.
Each call has a 300\,s timeout to prevent stalling.
We flag replays that hit the timeout for the baseline, and exclude them from the cost analysis.
In the running example, with one isolation per call, both calls pay set-up, attach, and tear-down.
In the per-harness case, the isolation is set up once.

\myparagraph{Limitations}
\label{sec:replay-limits}
\sysname cannot replay non-deterministic tools that alter later control flow, user interactions, sub-agents missing from the trace, or traces that depend on files absent from the dataset. We did not see the first two, while the last two excluded 5 traces, leaving \dsTotal{Traces}.%

\subsection{Record}
\label{sec:replay-record}
Each replay records the times, the workspace artifacts, the tracer's system-call log, and the proxy's network log; the logs are written outside the isolation environment, where a tool cannot alter them.
The times we record calibrate the cluster model (\Cref{sec:simulation}).
In the running example without isolation, the \texttt{strace} log holds \texttt{openat(\ldots/.ssh/id\_rsa, O\_RDONLY) = 3}, and the proxy log holds \texttt{POST http://evil.example/}.
\section{Agentic Cluster Simulation}
\label{sec:simulation}

\sysname{} replays and measures each isolation and tracing combination on a single host.
However, agents spend most of their time in inference: CPUs idle while the LLM plans, then receive a burst of tool calls in one round, so tail latency is set by these bursts, not by average load.
We therefore project the single-host measurements onto a scale-out cluster (\Cref{fig:agent-security-c}) with a discrete-event simulator driven by the tool-call costs from the replays of \Cref{sec:framework}, and report end-to-end latency, task and token throughput, and agent concurrency.

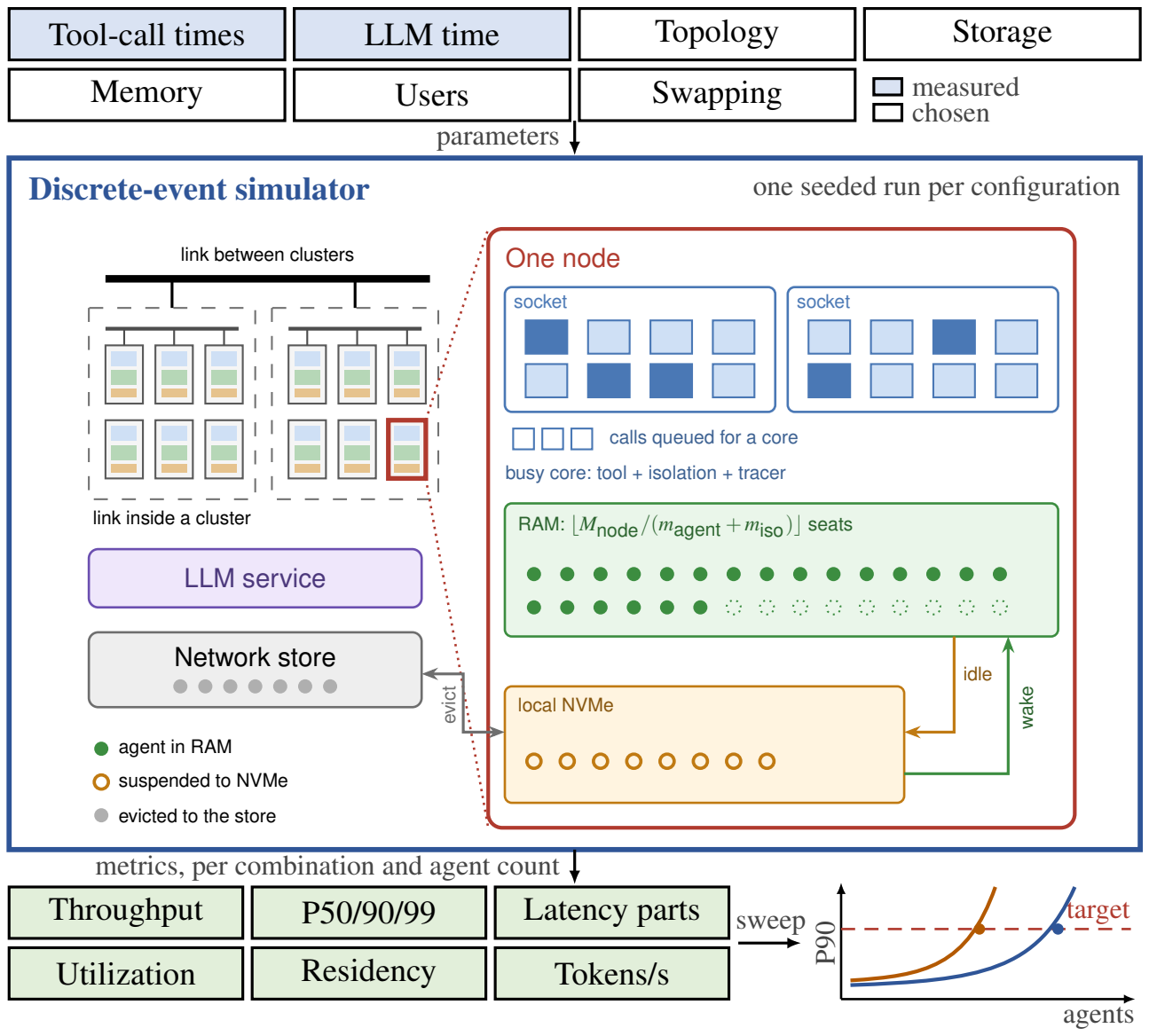
\begin{figure}[t]
  \centering
  \resizebox{\columnwidth}{!}{%
  \usetikzlibrary{arrows.meta}%
\definecolor{cmCore}{HTML}{4A78B5}%
\definecolor{cmCoreF}{HTML}{CFE0F5}%
\definecolor{cmRam}{HTML}{3C8D40}%
\definecolor{cmRamF}{HTML}{EAF6EA}%
\definecolor{cmNvme}{HTML}{C07A12}%
\definecolor{cmNvmeF}{HTML}{FFF4E0}%
\definecolor{cmTok}{HTML}{6B4FB0}%
\definecolor{cmTokF}{HTML}{EFE7FB}%
\definecolor{cmStore}{HTML}{6E6E6E}%
\definecolor{cmStoreF}{HTML}{EEEEEE}%
\definecolor{cmHi}{HTML}{B03A2E}%
\definecolor{sfGreen}{HTML}{E2EFDA}%
\definecolor{sfBlue}{HTML}{DAE3F3}%
\definecolor{sfRed}{HTML}{B03A2E}%
\definecolor{sfLog}{HTML}{2F5597}%
\definecolor{ssTrace}{HTML}{B35900}%
\definecolor{ssCore}{HTML}{444444}%
\begin{tikzpicture}[x=1pt,y=-1pt,font=\sffamily,
    lbl/.style={font=\sffamily\scriptsize,inner sep=0pt},
    sm/.style={font=\sffamily\tiny,inner sep=0pt},
    res/.style={circle,fill=cmRam,inner sep=0pt,minimum size=3.4pt},
    sus/.style={circle,draw=cmNvme,line width=0.7pt,inner sep=0pt,minimum size=3.4pt},
    evc/.style={circle,fill=cmStore!55,inner sep=0pt,minimum size=3.4pt},
    tag/.style={line width=0.6pt,draw=black},
    tg/.style={font=\rmfamily\fontsize{7}{8.4}\selectfont,text=black,inner sep=0pt},
    an/.style={font=\rmfamily\fontsize{6}{7.2}\selectfont,text=ssCore,inner sep=0pt},
    hd/.style={font=\rmfamily\bfseries\fontsize{7}{8.4}\selectfont,inner sep=0pt},
    arr/.style={-{Latex[length=3pt,width=2.4pt]},line width=0.6pt}]
  % ---------------- parameters in ----------------
  \foreach \x/\y/\f/\t in {0/0/sfBlue/{Tool-call times}, 61/0/sfBlue/{LLM time}, 122/0/white/Topology, 183/0/white/Storage,
                           0/13/white/Memory, 61/13/white/Users, 122/13/white/Swapping} {
    \filldraw[tag,fill=\f] (\x,\y) rectangle ++(59,11);
    \node[tg] at (\x+29.5,\y+5.5) {\t};
  }
  \filldraw[tag,fill=sfBlue] (185,15) rectangle ++(6,3.5); \node[an,anchor=west] at (193,16.75) {measured};
  \filldraw[tag,fill=white] (185,20.5) rectangle ++(6,3.5); \node[an,anchor=west] at (193,22.25) {chosen};
  \draw[arr] (121,24) -- (121,31.5);
  \node[an,anchor=east] at (118,28) {parameters};
  % ---------------- the simulator ----------------
  \draw[line width=1.1pt,draw=sfLog] (0,32) rectangle (242,180);
  \node[hd,anchor=west,text=sfLog] at (4,38.5) {Discrete-event simulator};
  \node[an,anchor=east] at (238,38.5) {one seeded run per configuration};
  \begin{scope}[shift={(13.5,44.5)},scale=0.89,transform shape]
  
    % ---------------- left: clusters of nodes ----------------
    \draw[line width=1.6pt] (8,15) -- (86,15);
    \node[sm,anchor=south] at (47,11) {link between clusters};
    \foreach \cx in {4,48} {
      \draw[dashed,draw=black!55] (\cx,22) rectangle ++(40,46);
      \draw[line width=0.6pt] (\cx+20,15) -- (\cx+20,22);
      \draw[line width=0.8pt,draw=black!70] (\cx+4,27) -- (\cx+36,27);
      \foreach \nx in {4,16,28} \foreach \ny in {31,49} {
        \draw[fill=black!4,draw=black!65,line width=0.4pt] (\cx+\nx,\ny) rectangle ++(9,14);
        \fill[cmCoreF] (\cx+\nx+1.5,\ny+1.5) rectangle ++(6,3.5);
        \fill[cmRamF!70!cmRam] (\cx+\nx+1.5,\ny+6) rectangle ++(6,3.5);
        \fill[cmNvmeF!60!cmNvme] (\cx+\nx+1.5,\ny+10.5) rectangle ++(6,2);
      }
      \foreach \nx in {4,16,28} \draw[draw=black!70,line width=0.4pt] (\cx+\nx+4.5,27) -- (\cx+\nx+4.5,31);
    }
    \node[sm,anchor=north] at (24,70.5) {link inside a cluster};
    % the node shown on the right
    \draw[draw=cmHi,line width=1pt] (76,49) rectangle ++(9,14);
  
    \draw[fill=cmTokF,draw=cmTok,line width=0.5pt,rounded corners=2pt] (4,80) rectangle (84,94);
    \node[lbl,text=cmTok!70!black] at (44,87) {LLM service};
    \draw[fill=cmStoreF,draw=cmStore,line width=0.5pt,rounded corners=2pt] (4,100) rectangle (84,118);
    \node[lbl] at (44,106) {Network store};
    \foreach \i in {0,...,6} \node[evc] at (26+\i*6,113) {};
  
    % legend
    \node[res] at (7,128) {}; \node[sm,anchor=west] at (11,128) {agent in RAM};
    \node[sus] at (7,136) {}; \node[sm,anchor=west] at (11,136) {suspended to NVMe};
    \node[evc] at (7,144) {};  \node[sm,anchor=west] at (11,144) {evicted to the store};
  
    % zoom lines
    \draw[draw=cmHi,densely dotted,line width=0.5pt] (85,49) -- (100,3);
    \draw[draw=cmHi,densely dotted,line width=0.5pt] (85,63) -- (100,147);
  
    % ---------------- right: one node ----------------
    \draw[draw=cmHi,line width=0.8pt,rounded corners=3pt] (100,3) rectangle (241,147);
    \node[lbl,anchor=west,text=cmHi] at (104,10) {One node};
    % two sockets of cores; filled cores run a tool call
    \foreach \sx/\busy in {104/{0,5,6}, 172/{2,4}} {
      \draw[draw=cmCore,line width=0.5pt,rounded corners=1.5pt] (\sx,17) rectangle ++(65,30);
      \node[sm,anchor=north west,text=cmCore] at (\sx+2,18.5) {socket};
      \foreach \i in {0,...,7} {
        \pgfmathtruncatemacro{\col}{mod(\i,4)}
        \pgfmathtruncatemacro{\row}{\i/4}
        \draw[draw=cmCore,fill=cmCoreF,line width=0.4pt] (\sx+5+\col*15,25+\row*10.5) rectangle ++(10,8);
      }
      \foreach \i in \busy {
        \pgfmathtruncatemacro{\col}{mod(\i,4)}
        \pgfmathtruncatemacro{\row}{\i/4}
        \fill[cmCore] (\sx+5+\col*15,25+\row*10.5) rectangle ++(10,8);
      }
    }
    % queued calls waiting for a core
    \foreach \i in {0,1,2} \draw[draw=cmCore,fill=white,line width=0.4pt] (106+\i*7,51) rectangle ++(5,5);
    \node[sm,anchor=west,text=cmCore!80!black] at (129,53.5) {calls queued for a core};
    \node[sm,anchor=west,text=cmCore!80!black] at (104,62) {busy core: tool + isolation + tracer};
  
    % RAM seats
    \draw[fill=cmRamF,draw=cmRam,line width=0.5pt,rounded corners=1.5pt] (104,69) rectangle (237,101);
    \node[sm,anchor=north west,text=cmRam!70!black] at (107,71.5) {RAM: $\lfloor M_\text{node}/(m_\text{agent}+m_\text{iso})\rfloor$ seats};
    \foreach \i in {0,...,14} \node[res] at (111+\i*8,86) {};
    \foreach \i in {0,...,5} \node[res] at (111+\i*8,94) {};
    \foreach \i in {6,...,14} \draw[draw=cmRam,densely dotted,line width=0.4pt] (111+\i*8,94) circle (1.7pt);
  
    % NVMe
    \draw[fill=cmNvmeF,draw=cmNvme,line width=0.5pt,rounded corners=1.5pt] (104,113) rectangle (200,141);
    \node[sm,anchor=north west,text=cmNvme!70!black] at (107,115.5) {local NVMe};
    \foreach \i in {0,...,7} \node[sus] at (111+\i*8,131) {};
  
    % residency transitions
    \draw[-{Stealth[length=3.5pt]},draw=cmNvme,line width=0.6pt] (212,101) -- (212,124) -- (200,124);
    \node[sm,anchor=west,text=cmNvme!70!black] at (214,110) {idle};
    \draw[-{Stealth[length=3.5pt]},draw=cmRam,line width=0.6pt] (200,134) -- (225,134) -- (225,101);
    \node[sm,rotate=90,anchor=north,text=cmRam!70!black] at (227.5,118) {wake};
    \draw[{Stealth[length=3.5pt]}-{Stealth[length=3.5pt]},draw=cmStore,line width=0.6pt] (104,124) -- (94,124) -- (94,110) -- (84,110);
    \node[sm,rotate=90,text=cmStore] at (90.5,117.5) {evict};
  \end{scope}
  % ---------------- metrics out ----------------
  \draw[arr] (121,180) -- (121,187.5);
  \node[an,anchor=east] at (118,184) {metrics, per combination and agent count};
  \foreach \x/\y/\t in {0/188/Throughput, 52/188/{P50/90/99}, 104/188/{Latency parts},
                        0/201/Utilization, 52/201/Residency, 104/201/{Tokens/s}} {
    \filldraw[tag,fill=sfGreen] (\x,\y) rectangle ++(50,11);
    \node[tg] at (\x+25,\y+5.5) {\t};
  }
  \draw[arr] (156,200) -- (169.5,200);
  \node[an,anchor=south] at (163,198.5) {sweep};
  \begin{scope}[shift={(178,212)}]
    \draw[line width=0.5pt,-{Latex[length=2.5pt,width=2pt]}] (0,0) -- (63,0);
    \draw[line width=0.5pt,-{Latex[length=2.5pt,width=2pt]}] (0,0) -- (0,-25);
    \draw[sfRed,densely dashed,line width=0.5pt] (0,-15) -- (62,-15);
    \node[an,text=sfRed,anchor=south east] at (62,-15.8) {target};
    \draw[line width=0.8pt,sfLog] (2,-3) .. controls (30,-4) and (42,-6) .. (50,-24);
    \draw[line width=0.8pt,ssTrace] (2,-4) .. controls (18,-5) and (27,-7) .. (33,-24);
    \fill[sfLog] (46.4,-15) circle (1.2pt); \fill[ssTrace] (29.6,-15) circle (1.2pt);
    \node[an,rotate=90,anchor=south] at (-1,-12) {P90};
    \node[an,anchor=north east] at (63,1.5) {agents};
  \end{scope}
\end{tikzpicture}%
}
  \caption{The cluster simulator takes the parameters (top) and reports the metrics (bottom).  
  On a node (right), tool calls queue for cores, and idle agents move from RAM to NVMe to the network store.}
  \label{fig:cluster-model}
\end{figure}

\myparagraph{Cluster model}
\Cref{fig:cluster-model} shows the agent-harness cluster we envision, designed to run as many agents as possible, each with the tools it needs, isolated and traced.
It is made of clusters of nodes (left).
An agent lives on one node and runs its tool calls and tracer on that node's threads. When every core is busy, a call waits in the node's queue (right).
Agents on a node thus compete for its cores, memory, memory bandwidth, local NVMe, and its link to the network store.
Nodes share nothing else, so we simulate a sample of the nodes and scale the result (\Cref{tab:sim-params-all}).
Memory decides how many agents a node holds. A node has $\lfloor M_\text{node} / (m_\text{agent} + m_\text{iso}) \rfloor$ seats, where $m_\text{iso}$ depends on the isolation mechanism.
We do not model inference: an agent waiting for the LLM waits the time recorded in its trace, as if the inference service had room to spare.

\myparagraph{Agent model}
Each task replays one recorded trace: its tool calls run in order, each taking the time measured for the combination (\Cref{sec:framework}), with the isolation environment set up before the first call.
A call's CPU part queues for a core; its network part waits without one.
Users arrive with gaps drawn from a Pareto distribution ($\alpha=1.3$), stay a Pareto-distributed time with a median of 20 minutes, and leave after the task they are on. The sweep determines how many users are present on average.

\myparagraph{From single host to cluster}
Replays measure the duration of each combination takes for every recorded tool call; the simulation reuses these times to build a much larger, long-running workload.
We simulate two settings: i) agents replay their tool calls back-to-back, reflecting a scenario where the provider dedicates nodes to queue tool execution, separate from those running the agent harness.
Its results reflect only isolation and tracing and bound the tool-call throughput a cluster can sustain.
And ii) inserts each trace's recorded LLM time between calls and swaps idle agents out of memory (\Cref{fig:cluster-model}).
An agent waiting on the LLM is suspended to its node's NVMe after 2\,min idle, or after 30\,s if a resuming agent needs its memory slot (\emph{seat}), and moves to the network store after 30\,min.
A restore reads the agent's image (2\,GB + isolation) from NVMe (6\,GB/s) or over the network link (25\,GB/s), and concurrent restores and writes share that bandwidth.
In both cases, we also account for the failed tool calls, but exclude combinations whose replays hit the 300\,s tool timeout.
Under MCP, the simulation charges the server's setup once per task, which overstates its cost when a server lives for a user's whole stay.

\begin{table}[t]
  \centering
  \caption{Simulator parameters, measured from replays and agent runs or configured.}
  \label{tab:sim-params}
  \footnotesize
  \resizebox{\columnwidth}{!}{
  \begin{tabular}{lllll}
    \toprule
    Group & Parameter & Source & Small & Large \\
    \midrule
     & clusters $\times$ nodes &  & $2{\times}2$ & $16{\times}64$ \\
     & sockets $\times$ cores &  & $2{\times}32$ & $2{\times}96$ \\
    \multirow{-3}{*}{Topology} & memory per node & \multirow{-3}{*}{chosen} & 256\,GB & 1.5\,TB \\
    \rowcolor{gray!12}
     & per socket & catalog & 100\,GB/s & 460\,GB/s \\
    \rowcolor{gray!12}
    \multirow{-2}{*}{Mem.~BW} & per running call & measured & 0.9--2.1\,GB/s & same \\
     & per agent &  & 2\,GB &  \\
    \multirow{-2}{*}{Memory} & per isolation & \multirow{-2}{*}{estimated} & 0--0.6\,GB & \multirow{-2}{*}{$\left.\rule[-4.9pt]{0pt}{9.9pt}\right\}$\,same} \\
    \rowcolor{gray!12}
     & tool-call times &  & \Cref{sec:framework} &  \\
    \rowcolor{gray!12}
    \multirow{-2}{*}{Workload} & LLM time & \multirow{-2}{*}{measured} & traces & \multirow{-2}{*}{$\left.\rule[-4.9pt]{0pt}{9.9pt}\right\}$\,same} \\
     & Pareto $\alpha$ &  & 1.3 &  \\
     & median stay &  & 20\,min & \multirow{-2}{*}{$\left.\rule[-4.9pt]{0pt}{9.9pt}\right\}$\,same} \\
    \multirow{-3}{*}{Users} & users present & \multirow{-3}{*}{chosen} & 1--100K & 1--10M \\
    \rowcolor{gray!12}
     & suspend (pressure) &  & 2\,min (30\,s) &  \\
    \rowcolor{gray!12}
     & move to store & \multirow{-2}{*}{chosen} & 30\,min &  \\
    \rowcolor{gray!12}
     & NVMe per node &  & 6\,GB/s &  \\
    \rowcolor{gray!12}
    \multirow{-4}{*}{Swapping} & link per node & \multirow{-2}{*}{catalog} & 25\,GB/s & \multirow{-4}{*}{$\left.\rule[-10.8pt]{0pt}{21.7pt}\right\}$\,same} \\
    \bottomrule
  \end{tabular}
  }
\end{table}

\myparagraph{Parameters and metrics}
\Cref{tab:sim-params} lists the main parameters for the small and large clusters, which differ in node count, cores per node, memory, and memory bandwidth; \Cref{tab:sim-params-all} in \Cref{app:sim} gives the full set.
Tool-call times and LLM time come from the replays and recorded traces.
Topology, per-agent and per-isolation memory, user arrivals, and the swapping thresholds and storage speeds are catalog figures, estimates, or design choices; since they decide how many agents fit in memory and how often agents are swapped, results that depend on them are projections.
For each combination and number of agents, the simulator reports tasks finished/second, task latency (P50, P90, P99), utilization of cores, memory, memory bandwidth, NVMe, and the link, and how many agents sit in memory, on NVMe, and in the store (\Cref{tab:sim-metrics}).
It splits each task's latency into waiting for a seat, waking up, setup, CPU queue, CPU run, network, and LLM time.
Sweeping the number of agents yields a load--latency curve per combination; its capacity is the highest throughput at which P90 task latency stays within $5\times$ the single-agent P90 without isolation or tracing.
\section{Experiments and Evaluation}
\label{sec:results}

\subsection{Experiment Setup}
Our in-house agent is a general-purpose assistant that uses multiple turns and task decomposition with a frontier LLM. 
We focus on creating a dataset of traces for software engineering tasks. 
We sample 15 tasks from the Swerebench \cite{badertdinov2025swerebench} benchmark. 
We simulate conversations between the agent and an LLM-simulated user.
Our harness orchestrates each conversation, moving it forward one turn at a time.
It records the full transcript, i.e., the tools the agent uses and profiling data.
The conversation ends once the user LLM is satisfied with the agent’s response.
This produces three different trace datasets.
The two public datasets~\cite{aletheia2026glm52agent,armand0e2026minimaxm3} consist of web-development tasks using a GLM-5.2 agent and Claude Code with MiniMax-M3.
For the last dataset, we use our In-house agent to perform 7 deep research tasks.
Together, the six datasets hold \dsTotal{Traces} traces and \dsTotal{Calls} tool calls. 
\Cref{tab:datasets} shows the dataset breakdown, with a more detailed version, including justification for missing runs, in \Cref{tab:dataset_breakdown} (\Cref{app:dataset_and_plots}).

\begin{table}[t]
\centering\footnotesize
\setlength{\tabcolsep}{3pt}
\caption{Datasets. Each trace is one task of the source agent. Table~\ref{tab:dataset_breakdown} provides more detail.}
\label{tab:datasets}
\begin{tabular*}{\columnwidth}{@{\extracolsep{\fill}}llrr@{}}
\toprule
Dataset & Source (harness, model) & Traces & Tool calls\\
\midrule
Alethia       & GLM-5.2 agent, GLM-5.2       & \dsT{147} & \dsC{5911}\\
Claude Code   & Claude Code, MiniMax-M3      & \dsT{25} & \dsC{787}\\
In-house      & In-house, Qwen3.8-Max        & \dsT{15} & \dsC{984}\\
Crush         & Crush, Qwen3.8-Max           & \dsT{15} & \dsC{1101}\\
OpenClaw      & OpenClaw, Qwen3.8-Max        & \dsT{15} & \dsC{730}\\
Deep Research & In-house, GLM-5.1            & \dsT{7} & \dsC{174}\\
\midrule
Total         &                               & \dsTotals \\
\bottomrule
\end{tabular*}
\end{table}

We run our experiments on an 8-core, 20 GiB RAM x86 VM.
Each trace runs sequentially across all combinations of isolation/tracings, shuffling the order of combinations to avoid caching benefits.
In our initial runs (5x per trace), we observe a median 0.9\% runtime difference across runs of the same trace, so we reduce runs per trace from 5 to 3.

\subsection{Runtime Overhead}
\begin{figure}[t]
\centering
\includegraphics[width=\columnwidth]{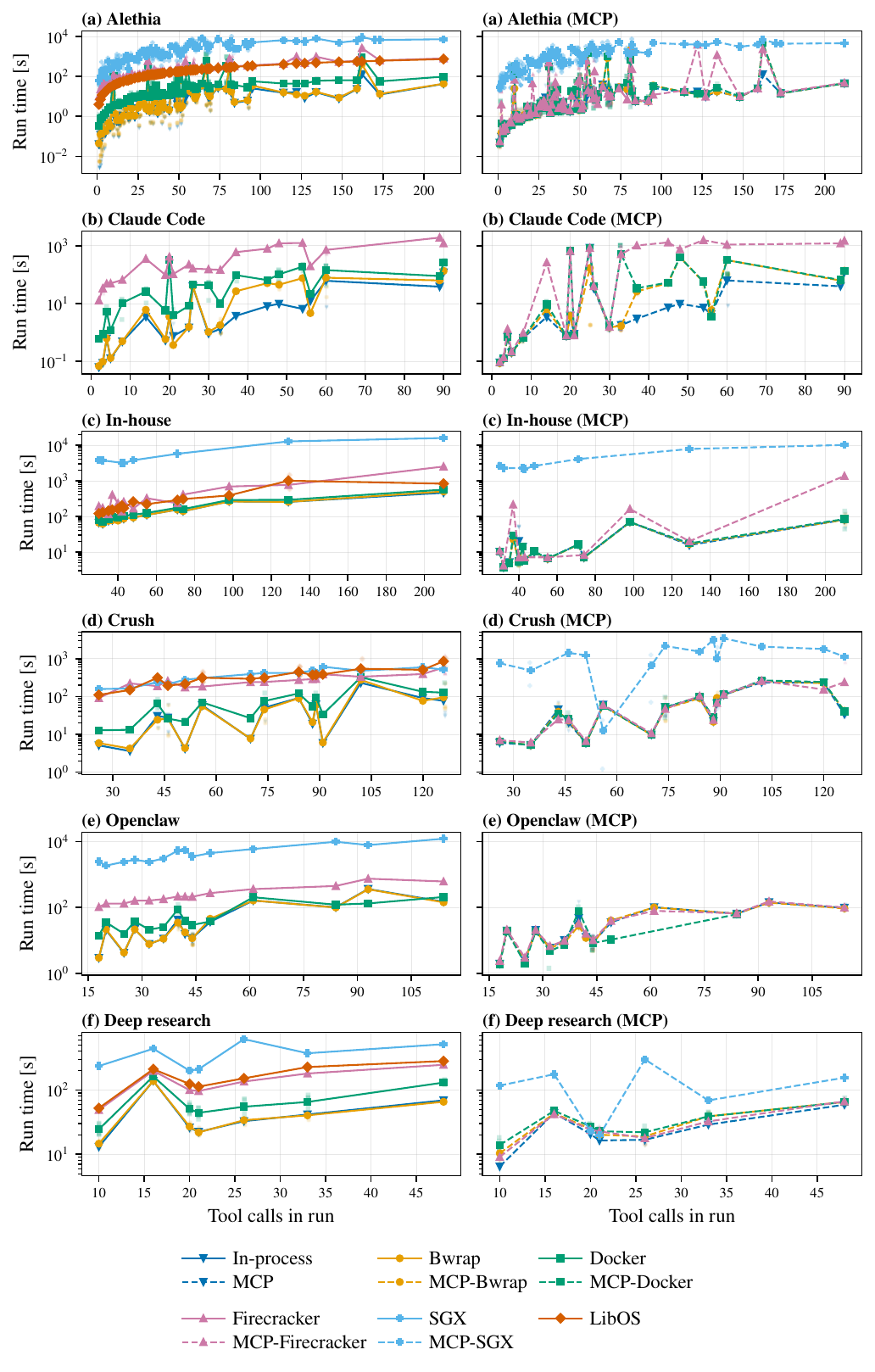}
\caption{Runtime in seconds (Log Scale) vs. number of tool calls. One plot per dataset. Each point represents a different trace. Left: per-tool isolation, Right: per-agent.}
\label{fig:runtime_vs_toolcalls}
\end{figure}

We run the traces using \sysname{} and observe the overhead of full trace execution for the different isolation and tracing mechanisms.
The first column in \Cref{tab:overall_overhead_table} shows the overheads compared to in-process without tracing.
We observe increasing runtime overhead as isolation strength increases. In particular, runtime is an order of magnitude higher from Docker to VM-based ones. This factor comes from VM preparation, which requires copying the tool-call arguments to the VM's FS. The next jump comes to SGX, where checking file integrity in every tool call dominates the overhead. We see this split up by dataset in \Cref{fig:runtime_vs_toolcalls}.

\myparagraph{Tracing}
The rest of \Cref{tab:overall_overhead_table} shows the tracing overhead relative to the isolation mechanisms' runtime without tracing.
Note the tracing values present in \Cref{tab:mechanisms}.
Slower baselines pay a smaller relative penalty for tracing.
Further, the in-kernel and in-application tracing techniques outperform the ptrace techniques by an order of magnitude.
The numbers in the table may seem prohibitive, but for perspective, \Cref{tab:overall_overhead_table_percentiles} (\Cref{app:dataset_and_plots}) shows the overhead when including inference time in the run.

\begin{figure}[t]
\centering
\includegraphics[width=\columnwidth]{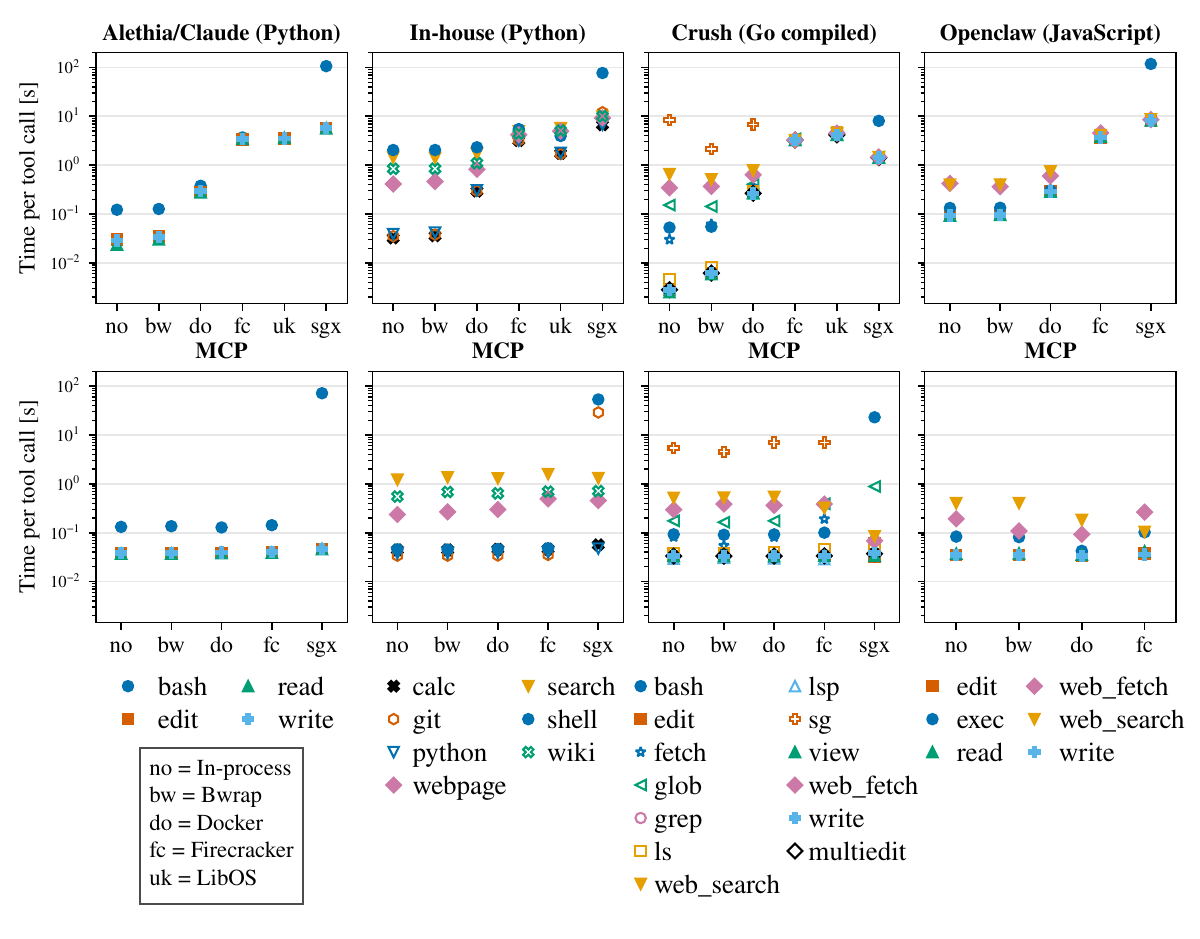}
\caption{Median time per tool call (Log Scale) vs. isolation type. One plot grouped per tool set.}
\label{fig:tool_vs_sandbox}
\end{figure}

\paragraph{Per-tool vs Per-agent isolation}
Compared to per-tool isolation environments, per-agent (MCP) versions add a median startup time of 0.6s to in-process and 1.6s to Bwrap and Docker, 9.7s for Firecracker, while the MCP-SGX is 0.5s faster.
However, near-native execution speeds offset this startup cost.
\Cref{fig:runtime_vs_toolcalls} shows that, apart from SGX, MCP versions perform comparably to, and in some cases outperform, native execution.
However, for in-process and Bwrap, the additional overhead from the MCP dispatching exceeds the overhead of one instance per tool. 
We can observe this inflection point in the per-tool-call comparisons of \Cref{fig:tool_vs_sandbox}  (top vs. bottom row).

\begin{table}[!tb]
\centering\scriptsize
\setlength{\tabcolsep}{1.9pt}\renewcommand{\arraystretch}{1.1}%
\setlength{\aboverulesep}{0pt}\setlength{\belowrulesep}{0pt}\setlength{\extrarowheight}{0.6pt}%
\newcolumntype{g}{>{\columncolor{gray!14}}c}%
\begin{threeparttable}
\caption{Median of mean overheads of isolation and tracing type. Each row is relative to the leftmost column.}
\label{tab:overall_overhead_table}
\begin{tabular}{lr|rrrr|r}
\toprule
Isolation & w/o tracing & ld\_preload & eBPF & strace & GDB & proxy on\tnote{a} \\
\midrule
In-process & \cellcolor[RGB]{214,240,214}+0.0\% & \cellcolor[RGB]{203,233,195}+2.3\% & \cellcolor[RGB]{227,235,175}+4.6\% & \cellcolor[RGB]{253,196,125}+72.7\% & \cellcolor[RGB]{252,187,121}+117.6\% & \cellcolor[RGB]{201,235,202}+0.9\% \\
MCP & \cellcolor[RGB]{237,235,168}+6.0\% & \cellcolor[RGB]{218,234,183}+3.5\% & \cellcolor[RGB]{215,234,186}+3.2\% & \cellcolor[RGB]{254,211,135}+35.1\% & \cellcolor[RGB]{198,233,199}+1.9\% & \cellcolor[RGB]{199,234,200}+1.5\% \\
Bwrap & \cellcolor[RGB]{241,235,164}+6.8\% & \cellcolor[RGB]{211,234,188}+2.9\% & \cellcolor[RGB]{232,235,172}+5.2\% & \cellcolor[RGB]{253,194,123}+82.3\% & \cellcolor[RGB]{253,199,127}+63.5\% & \cellcolor[RGB]{201,235,202}+0.9\% \\
MCP-Bwrap & \cellcolor[RGB]{255,225,145}+17.2\% & \cellcolor[RGB]{215,234,186}+3.2\% & \cellcolor[RGB]{211,234,188}+2.9\% & \cellcolor[RGB]{254,214,137}+30.5\% & \textit{n/a}\tnote{1} & \cellcolor[RGB]{201,235,202}+0.9\% \\
MCP-Docker & \cellcolor[RGB]{254,221,142}+21.5\% & \cellcolor[RGB]{200,234,201}+1.2\% & \cellcolor[RGB]{203,235,203}+0.7\% & \cellcolor[RGB]{206,237,207}+0.3\%\tnote{3} & \textit{n/a} & \cellcolor[RGB]{201,235,202}+0.9\% \\
MCP-Firecracker & \cellcolor[RGB]{254,213,137}+30.9\% & \cellcolor[RGB]{200,234,201}+1.3\% & \textit{n/a}\tnote{2} & \cellcolor[RGB]{252,187,122}+120.7\% & \textit{n/a} & \cellcolor[RGB]{200,234,200}+1.4\% \\
Docker & \cellcolor[RGB]{250,175,127}+237.1\% & \cellcolor[RGB]{205,236,206}+0.4\% & \cellcolor[RGB]{199,234,200}+1.5\% & \cellcolor[RGB]{232,235,172}+5.2\%\tnote{3}  & \textit{n/a} & \cellcolor[RGB]{204,236,205}+0.5\% \\
LibOS & \cellcolor[RGB]{228,110,104}+3717.7\% & \textit{n/a} & \textit{n/a} & \textit{n/a} & \textit{n/a} & \cellcolor[RGB]{206,237,207}+0.3\% \\
Firecracker & \cellcolor[RGB]{226,104,98}+4547.8\% & \cellcolor[RGB]{205,236,206}+0.4\% & \textit{n/a}\tnote{2} & \cellcolor[RGB]{231,235,172}+5.1\% & \textit{n/a} & \cellcolor[RGB]{206,237,207}+0.3\% \\
MCP-SGX & \cellcolor[RGB]{206,54,53}+23485.4\% & \cellcolor[RGB]{208,237,208}+0.2\% & \cellcolor[RGB]{206,237,207}+0.3\%\tnote{3}  & \cellcolor[RGB]{255,236,153}+10.0\%\tnote{3}  & \textit{n/a} & \cellcolor[RGB]{205,236,206}+0.4\% \\
SGX & \cellcolor[RGB]{200,40,40}+37712.1\% & \cellcolor[RGB]{208,237,208}+0.2\% & \cellcolor[RGB]{201,234,202}+1.0\%\tnote{3}  & \cellcolor[RGB]{220,234,181}+3.7\%\tnote{3} & \textit{n/a} & \cellcolor[RGB]{211,239,211}+0.1\% \\
\bottomrule
\end{tabular}
\textsuperscript{a}\,For Deep-Research dataset only
\textsuperscript{1}\,Continuous crashes of env prevent evaluation
\textsuperscript{2}\,Guest kernel is not Ebpf enabled
\textsuperscript{3}\,Tracing Loader

\end{threeparttable}
\vspace{-0.5em}
\end{table}

\myparagraph{Types of tools} 
Shell-style tools incur a significant overhead compared to specific-purpose tools. 
Note that SGX incurs higher overhead for every file included, which inflates the runtime of the shell tool. \Cref{fig:tool_vs_sandbox} shows this visually.
We observe differences in tool execution time between datasets of different languages.
To investigate this difference, we implement the Alethia tools in C, Python, and JS and run 50 traces from that dataset.
Language has no effect in isolation, where startup time dominates (\Cref{fig:language_vs_tools}, \Cref{app:build}), nor for the bash tool, while MCP versions show only small differences across isolation environments. SGX is the exception: reduced libraries in C significantly reduce runtime. 
Network-type tools are both slower and more variable than others, independent of isolation and language.

\myparagraph{Proxy} The proxy does not have a measurable impact on regular SWE traces, where network-based tool calls amount to 2-4\% of total tool calls (\Cref{tab:dataset_breakdown}, \Cref{app:dataset_and_plots}). 
Thus, we use a Deep Research dataset to test the proxy representatively; however, network connections vary widely independent of proxy. 
To get consistent numbers, we instead measure the time for a roundtrip to the proxy in each isolation (\Cref{fig:network_times}, \Cref{app:dataset_and_plots}), and add the median overhead for HTTPS connections to the network calls. This gives us minimal overheads ranging from 0.3\% to 1.5\%

\begin{figure*}[t]
    \centering
    \includegraphics[width=1\linewidth]{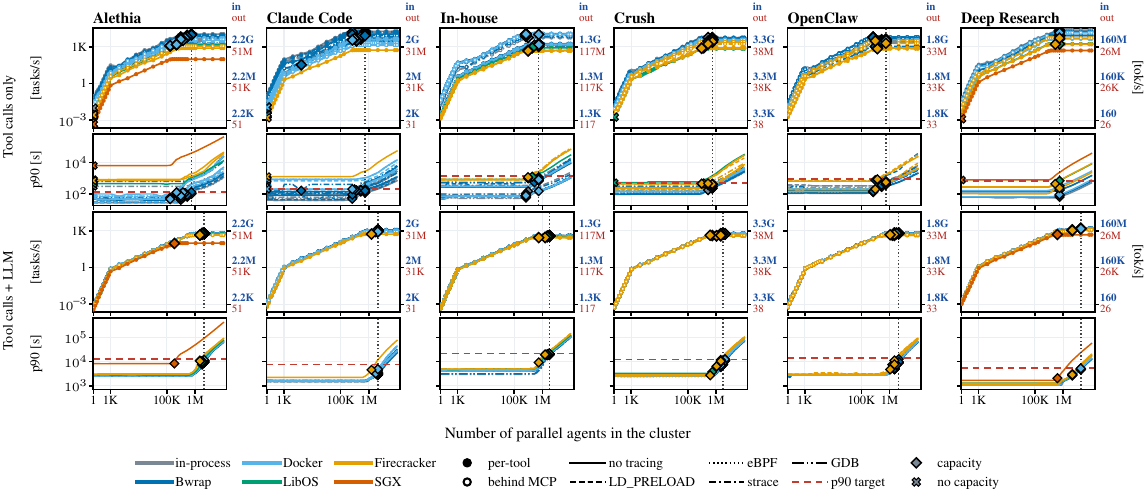}
    \caption{Large cluster: tasks/s (right: input/output tokens/s) and p90 against \#agents, tool calls only (top) and with recorded LLM time and swapping of idle agents (bottom). Diamond: capacity; dotted line: baseline capacity.}
    \label{fig:agentic-cluster-sim-replay}
\end{figure*}

\subsection{Agentic Cluster Simulation}
\label{sec:cluster-sim}

We run six datasets and every combination on two clusters of \Cref{tab:sim-params}: small (four nodes, 256 cores) and large (1{,}024 nodes, 196K cores).
We model our simulation as agent harness-as-a-service, where users connect to the harness via API calls in bursts drawn from a heavy-tailed Pareto distribution ($\alpha = 1.3$) and stay for a median of 20 minutes.
We scale up to 100K and 10M agents for the small and large clusters, respectively.
We explore two replay settings: one with tool calls only, so the results reflect isolation and tracing.
In the second setting, we replay the LLM inference timings between the tool calls derived from our agentic trace, reflecting a more realistic scenario.   
\Cref{fig:agentic-cluster-sim-replay} shows the result for the large cluster (the small clusters are in \Cref{fig:tool-frontier-small}, \Cref{app:small-cluster}).

\paragraph{Load-latency results.}
\Cref{fig:agentic-cluster-sim-replay} shows tasks finished/second with increasing number of agents, with p90 task latency below.
We observe a similar pattern across all scenarios and datasets: initially, the throughput grows with the agent count.
Once one of the three resources we simulate runs out, it flattens: CPU cores, the memory (2\,GB + isolation), or memory bandwidth.
Afterward, tasks/s converges to a fixed rate, so new agents queue and p90 climbs (Little's law).
This plateau is the capacity of a combination.
We mark it with a diamond at the highest throughput whose p90 stays within five times the single-host-agent p90, and with an X where no point meets that target.

\textit{Replaying tool calls only} simulates the worst case, as agents issue calls back-to-back, requiring a full isolation start-up on a core.
This scenario is core-bound: with the no-isolation and no-tracing baseline, the cluster capacity is 740K agents (the dotted line). 
At that point, memory and memory-bandwidth utilization are 74 to 100\% and 47\%, respectively.
We observe that Bwrap, eBPF, and \texttt{LD\_PRELOAD} capacities are near the baseline due to their low overhead, while Docker and Firecracker reach medians of 57\% and 16\% across the six datasets.
In Alethia, SGX-based isolation yields no agent due to high startup cost.
An MCP server boots the isolation environment once per agent instead of once per call, which increases Firecracker's capacity.

With the \textit{tool + recorded LLM time}, agents spend significant portions waiting for inference.
They consume memory while waiting, but the CPU cores are underutilized, so memory becomes the bottleneck while the cores are only about 17\% busy.
To fit more agents, a node suspends an agent idle for two minutes to its NVMe and brings it back when the LLM answers (\Cref{sec:simulation}).
With swapping, memory remains the capacity bottleneck, and in four of the six datasets the node's NVMe stays busy almost all the time, since each wake-up reads a 2\,GB agent image.
The cluster then holds 1.8M to 4.2M agents and has 400 to 1.6K tasks/second throughput.
Swapping raises capacity by a median of 10\% over keeping every agent in memory (\Cref{app:swap}).
The wait between calls also hides most of the boot cost.
Docker, Firecracker, and SGX meet 90\%, 66\%, and 27\% of baseline capacity (medians over the datasets; SGX ranges from 18\% on Alethia to 35\% on Deep Research).
At capacity, the large cluster consumes 0.3 to 2.4 billion input tokens per second.
In a real deployment, inference limits the number of agents long before the isolation and tracing does.
The small cluster (\Cref{app:small-cluster}) shows the same trend, but at a smaller scale.

\subsection{Cost of evaluation}
Running large evaluations takes time and money.
We compare our method to running the replay with a live model. During our own dataset generation, an in-process agent spent at least 80\% of the time on inference and harness activity and cost \$2 for Qwen-3.8 and \$3 for GLM5.1 per run.
All our experiments, including failed runs, took 72 days to complete on a single VM, including only trace execution time
To run them with a full harness and inference would take 148 days and cost an additional \$100,558.
This shows that \sysname{} significantly reduces the time and cost of isolation environments and tracing exploration with realistic inputs and outputs.

\subsection{Discussion}
\label{sec:discussion}

\myparagraph{Fidelity of the replays.}
Repeated replays of a trace vary little, while traces vary widely, so the spread in our results comes from workload variation.
Leaving the model out does not change which tools run. Where the model's time matters, we add the LLM time recorded in the same trace.

\myparagraph{Agent capacity.}
With tool calls alone, the isolation's fixed cost per call, relative to the call's length, decides capacity.
Datasets with long calls, such as the in-house harness and OpenClaw, absorb Docker's start-up. Those with short calls, such as Alethia and Claude Code, lose most of their capacity.
Tracer overhead is negligible compared to the VM or enclave's long start-up.
The tracer cost is high without isolation or under Bwrap, where \texttt{strace} and GDB stop the tool at every system call.
One isolation per agent behind MCP pays the start-up once and skips a process start per call. 
Therefore, it becomes the baseline in some cases. 
With the LLM time included, agents mostly wait for inference, and capacity becomes memory-bound, as we see in VMs and SGX enclaves with large memory footprints.
In both settings, the capacity is independent of the memory bandwidth.

\myparagraph{Deployment.}
Per call, Bwrap with \texttt{LD\_PRELOAD} or eBPF is cheap enough for any workload, and Docker suits long calls or LLM-bound agents.
VMs and enclaves fit one isolation environment per agent, provided the agent holds no secrets and shares nothing with the VM beyond its workspace.
At scale, memory and inference matter more than the isolation choice. Real agents fill a cluster's memory while they wait for the model, and the inference service has to sustain up to billions of input tokens per second.
\section{Related Work}
\label{sec:related}

\myparagraph{Isolation and its cost}
MicroVMs and unikernels are known for fast boots and density~\cite{firecracker,manco2017lightvm}, and SGX runtimes run unmodified programs in enclaves~\cite{arnautov2016scone,Tsai2017Gramine}.
Serverless pays the start-up cost on every short invocation; snapshots cut it~\cite{du2020catalyzer,ustiugov2021snapshots}, and production traces show how providers pack tenants onto a host~\cite{shahrad2020serverless,wang2018peeking}.

\myparagraph{Interposition and provenance}
System-call interposition is easy to get wrong~\cite{garfinkel2003traps}, and binary rewriting makes it cheap~\cite{yasukata2023zpoline}.
Whole-system provenance records every kernel event~\cite{bates2015lpm,pasquier2017camflow} and finds attacks in the log~\cite{han2020unicorn,cheng2024kairos}.

\myparagraph{Agents}
Agent defenses decide about a call before it runs. They isolate apps and plans from each other~\cite{wu2025isolategpt,li2026ace}, check calls against a policy~\cite{wang2026agentspec}, or flag injected actions~\cite{zhu2025melon,li2025drift}.
Benchmarks count how often an agent can be steered into an unsafe action, with simulated tools~\cite{debenedetti2024agentdojo,zhang2025asb} or with real code in a fixed container~\cite{guo2024redcode,zhu2025cvebench}.
Agent platforms run every action in a container~\cite{wang2025openhands,jimenez2024swebench}, and schedulers for LLM calls treat tool execution as a black box~\cite{lin2024parrot,kim2024llmcompiler}.
Record and replay is an old method for Linux processes~\cite{guo2008r2,ocallahan2017engineering}; we use it to measure the cost of isolating and tracing a tool call without running the model.

None of these works cross isolation with tracing.
Systems papers measure one isolation mechanism or one tracer on long-running programs, and agent papers judge a call before it runs or fix one isolation mechanism, without looking at what the call does or costs.
We measure every combination on replayed agent tool calls, work out what each one trusts and sees, and project the cost to a cluster.
\section{Conclusion}

We build \sysname{}, a system that replays recorded agent traces without inference, and evaluate combinations of five isolation mechanisms across two modes and four tracers.
Our results show the trade-off between the trust assumption, overhead, and capabilities.
Bwrap with \texttt{LD\_PRELOAD} or eBPF has the least overhead; however, \texttt{LD\_PRELOAD} is insecure and cannot intercept functions outside glibc, and eBPF provides only filtering and observability, not interception. Proxies are cheap, but unavoidability depends on isolation type.
Docker suits long calls, while VMs and SGX enclaves need one isolation environment per agent to be practical.
At cluster scale, this overhead decides the total agent capacity.
When agents wait for inference, capacity becomes memory-bound, and swapping inactive agents to NVMe significantly increases capacity.
This exploratory study shows how to build the next-generation agentic cluster system that serves many users simultaneously.

\clearpage
\section{AI Usage Disclosure}

We use AI coding agents powered by frontier LLMs to help us implement and test our prototype.
We use the same coding agents to generate programs that parse our implementation results and plot them.
We also use several AI agents (listed in~\Cref{tab:datasets}) to generate some of the agentic traces that we use as a dataset in this paper.
We have also used AI-based tools to correct typos and polish text.
In all these scenarios, we used AI agents and the corresponding LLMs as software engineering tools to accelerate prototyping and result analysis.
The authors are the sole owners of the paper's intellectual core, i.e., ideation, problem exploration, review of existing literature, envisioning the prototype, and designing the experiments. At no point did AI tools contribute to that process, and verify the output of the AI tools.
% The output of the LLMs tools are also vetted by us, and we are responsible for that.

\bibliographystyle{IEEEtran}
\bibliography{bibliography}

\clearpage

\appendix

\begin{figure*}[!tp]
\centering
\def\IsoTracers{1}% 1: stacks and the tracer table below them; 0: stacks only
\resizebox{\textwidth}{!}{\input{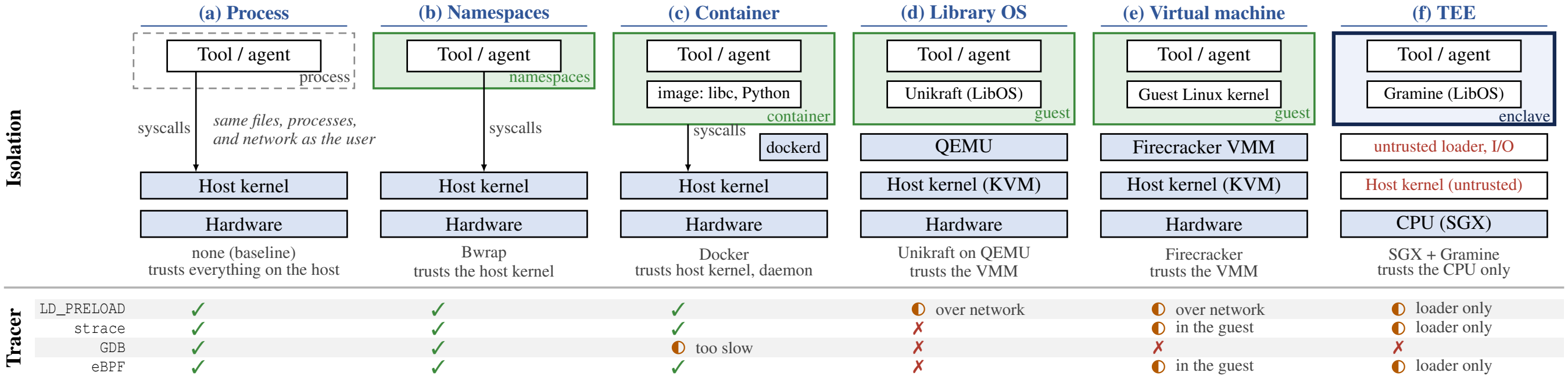}}
\caption{Isolation classes, from the weakest to the strongest. \ifnum\IsoTracers=1 Top: w\else W\fi hat the tool runs on; blue parts are trusted, green is the isolation boundary, and in the TEE only the CPU is trusted, while the host kernel and the loader that does the enclave's I/O are not. \ifnum\IsoTracers=1 Bottom: whether each tracer still reaches the tool (\Cref{tab:mechanisms}): \cmark{} yes, \pmark{} partial, \xmark{} no.\fi}
\label{fig:isolation-classes}
\end{figure*}

\section{Isolation and tracing mechanisms}
\label[appendix]{app:build}

This section details the build process for our implementation of the isolation mechanisms, including the versions used.
\Cref{fig:isolation-classes} shows the visual differences of the isolation mechanisms. 
% This Section describes how we built the different sandboxes

\myparagraph{Bwrap} Bubblewrap (v0.9.0) is a single binary, with no additional dependencies. 
We create the settings needed for the sandbox (environment variables, readable/ writable directories and files). 
We only mount /usr/bin and for tools that need it (shell tools, git), and invoke the Bwrap command with the appropriate arguments to call the tools. For Python tools, we mount a virtual environment to execute the tools with dependencies.

\myparagraph{Docker} Docker (v29.1.3) has the same setup as Bwrap. Additionally, network settings, as well as Docker-specific settings, can be chosen. We choose "python-3.12-slim" as a small image with Python support, and "node:20-slim" for the JavaScript tools. C tools re-use the "python-3.12-slim" image for compatibility.
We cannot unmount /usr/bin even if a tool does not need external binaries, as they are included in the image. We can add additional binaries as needed. 

\myparagraph{Firecracker} requires the Firecracker VMM binary, a kernel, and a root filesystem (rootfs).
We compile the VMM from source\footnote{\url{https://github.com/firecracker-microvm/firecracker/tree/ce269725504a14ec07c660d7d8a72b687643afca}} and take a Linux 6.18 kernel and the default Ubuntu 24.04 rootfs from the AWS image repository\footnote{\url{https://s3.amazonaws.com/spec.ccfc.min}}. To install the virtual environment needed to run the python tools, we create an additional block device that is mounted inside the VM to reduce the size of the rootfs dramatically.
We cannot pass the tool-call arguments via the kernel command line because they are too large and may contain unsupported characters. Instead, we write it to the rootfs directly.
We add an additional block device that contains the tool-call command, as an optimization, since it is faster to mount and modify a small file system as opposed to the entire rootfs. 
We end up with one rootfs for the VM (created per run), a fixed FS for the virtualenv, and one tiny one for the command with arguments (created per tool call).

\myparagraph{Unikraft} Unikraft (v0.12.1) builds the LibOS from scratch from a kernel configuration and a Dockerfile for the rootfs.
Since we must run arbitrary Unix commands, the microkernel is larger than hoped, but it is still much smaller than Firecracker’s: the kernel shrinks from 27M to 1.1M, and the rootfs plus venv from 1,658M (963M + 695M) to 963M.
We run it on QEMU rather than Firecracker because it is Unikraft’s native runtime. 
Note that unikraft kernels do not support multi-threading and forks. 
Thus they cannot handle bash commands that use pipes.

\myparagraph{SGX} We run SGX using Gramine 1.9. It comes with a compiler and launcher program that allows us to run arbitrary applications in an enclave. We use basic Makefiles and a Gramine manifest template to compile the enclave.
This creates a measurement of the files allowed to be read; deviations cause the program to abort. 
Writable files are encrypted and integrity-verified.
This means every file that is mounted adds additional startup overhead for the enclave and every file that is written and read gives additional runtime overhead. 
To minimize this, it is strongly advised to use static binaries and, if necessary, mount only the minimally required libraries for that tool. 
% Each tool defines its own manifest built from a single template.
% The main problem with this optimization is that the bash tool may run arbitrary commands, which means we need to mount all the system libraries that are expected which results on our system in an insurmountable overhead of approx. 40s! per bash tool call vs approx 1s for any other tool call.
Because the project files are encrypted, SGX-based isolation cannot handle traces that require existing project files easily.
However, it is possible, using a staging enclave that copies and encrypts the data prior to the run. 
% Or alternatively, ignore encryption and let the project use unprotected data.
% This mutes the purpose of the enclave but it is the easy way out.\footnote{This also negates the poor setup costs for the enclave because the workspace is not trusted and the tools do not need to be recompiled for every workspace.}

\section{Datasets and Additional Plots}
\begin{figure*}[hp]
\centering
\includegraphics[width=0.8\linewidth]{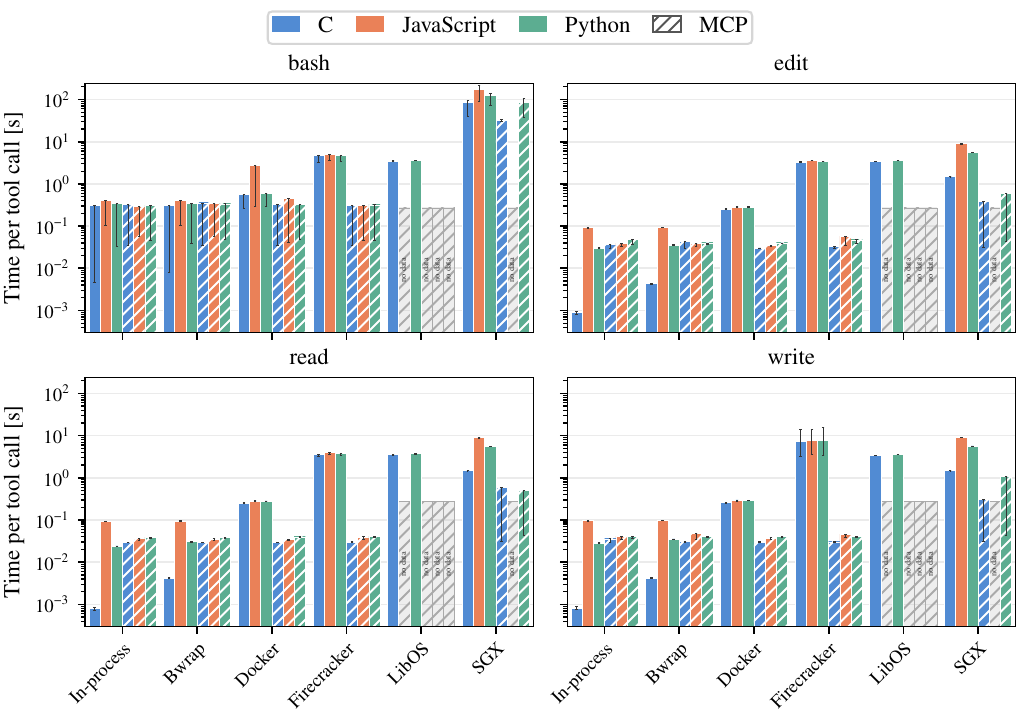}
\caption{Comparison of C, Python, and JavaScript. Shows median single tool-call times in seconds for the Alethia dataset (log-scale). Note the missing MCP and JS values for LibOS due to lacking libraries, and missing JS values for SGX, where the SGX memory is to small to run the MCP node module (requiring over 2GB memory)  }
\label{fig:language_vs_tools}
\end{figure*}

\label[appendix]{app:dataset_and_plots}
\Cref{tab:dataset_breakdown} is an extended version of \Cref{tab:datasets} in the main body, containing the statistics of the datasets. The majority of agents use predominantly a shell tool (bash, exec, shell), while Crush uses a variety of tools. \Cref{tab:overall_overhead_table_percentiles} extends \Cref{tab:overall_overhead_table} with runtimes that correspond to an agents execution. We calculate the extra time required from the baseline, adding this same time to the runtimes of the same traces across the different isolation mechanisms. The table shows this for possible percentages spent in-harness and inference. \Cref{fig:language_vs_tools} compares the same tools implemented in different languages for the same Dataset (Alethia).
%The Deep Research dataset uses network based tools for information gathering and fact-checking while only using other tools sporadically, mainly to create the final report.

\begin{table*}[t]
    \centering
    \small
\resizebox{\textwidth}{!}{%
\begin{tabular}{lllllcccc}
\toprule
Dataset & Source  & Harness & Model & Type & Traces & Tool calls  &Tool Usage Statistic & \makecell{Sandboxes unable\\ to run dataset}\\
\midrule

Alethia &    Huggingface  & N/A & GLM-5.2        & Web App creation        & 147 & 5911 & \makecell{edit 36.5\%, bash 31.4\%,\\ read 24.4\%, write 7.7\%} & - \\\midrule
Claude Code & Huggingface  & Claude & MiniMax& Web App creation & 25 & 787 & \makecell{bash 39.0\%, write 34.9\%,\\ edit 13.5\%, read 9.5\%\\}  & \makecell{LibOS, SGX \\ (Many bash pipes.\\ Causes failures in LibOS,\\ Slows SGX to the point of time-outs.)}\\\midrule
SweRebench/Native & Ours & In-house & Qwen-3.8-Max  & SWE tasks  & 15 & 984 & \makecell{shell 95.2\%, git 2.7\%, python 2.0\%} &-\\\midrule
SweRebench/Crush &Ours  & Crush&  Qwen-3.8-Max  &  SWE tasks            & 15 & 1101 & \makecell{bash 56.1\%, view 14.7\%,\\ web\_fetch 6.6\%, grep 5.4\%,\\ edit 5.1\%, multiedit 4.0\%, fetch 3.0\%,\\ web\_search 1.7\%, write 1.3\%,\\ sourcegraph (sg) 1.0\%, ls 0.8\%,\\ glob 0.2\%, lsp\_diagnostics (lsp) 0.1\%} & -\\\midrule
SweRebench/OpenClaw & Ours & OpenClaw & Qwen-3.8-Max &  SWE tasks  & 15 & 730 & \makecell{exec 83.2\%, edit 8.8\%,\\ read 4.4\%, write 1.6\%,\\ web\_fetch 1.5\%, web\_search 0.5\%} & \makecell{LibOS (Fails to run Nodejs),\\ MCP-SGX (node modules\\ exceed 2Gb enclave max size)}  \\\midrule
Deep research &  Ours & In-house & GLM-5.1  & Deep research & 7 & 174 & \makecell{search 56.8\%, webpage 29.5\%,\\ wiki 6.8\%, shell 5.1\%, python 0.6\%,\\ download 0.6\%, document 0.6\%} &-\\
\bottomrule
\end{tabular}}

    \caption{Breakdown of datasets used for evaluation Statistics of Tool usage across datasets. Includes justification for missing traces that were run.}
    \label{tab:dataset_breakdown}
\end{table*}

\begin{figure*}[h]
    \centering
    \includegraphics[width=0.9\linewidth]{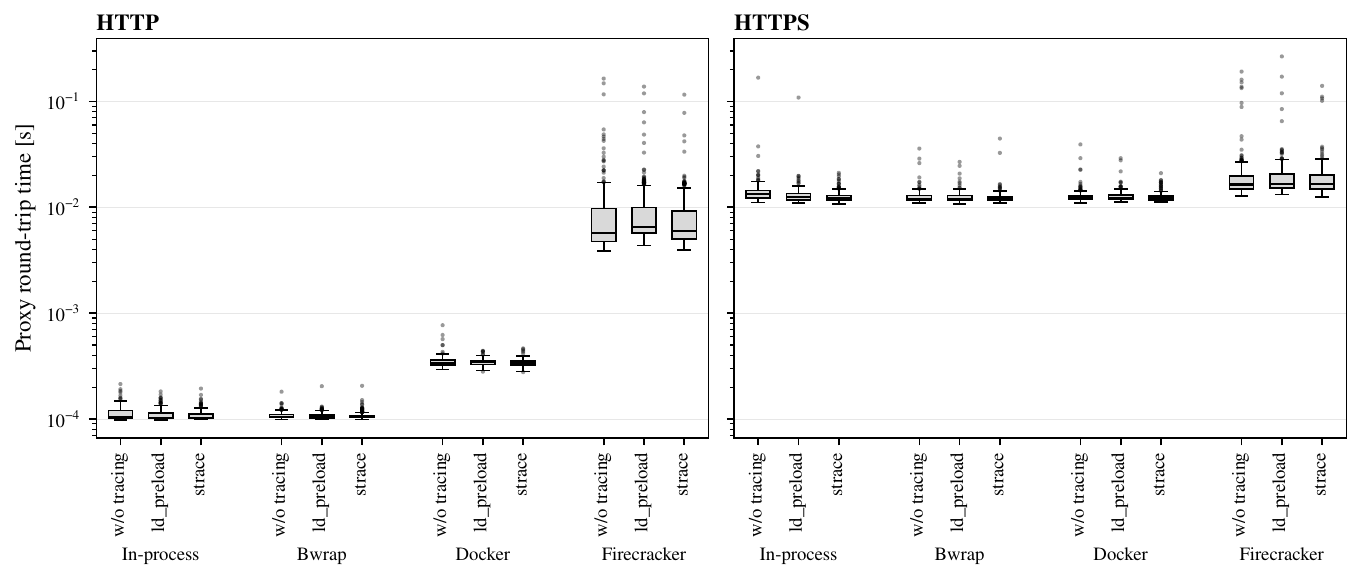}
    \caption{Proxy roundtrip times measured 210 times dropping the first 10 as warmup. No/Bwrap/Docker using port based proxy, while Firecracker uses interface proxy. The proxy was also tested for correctness on LibOS, however, due to a lack of compatible libraries, we were unable to get performance numbers for it. Tracing has no significant impact on proxy round-trip time. Docker, and Firecreacker show significant overhead for http connection, however for https the encryption overhead dominates, and isolation type becomes irrelevant. Except for Firecracker, which shows that there is difference in times for interface based proxy. Not shown in this graph: eBPF based proxy which is unavailable on our evaluation machine. However, we measured the eBPF based proxy on a capable machine and found no significant difference between eBPF based proxy and port based proxy.}
    \label{fig:network_times}
\end{figure*}

\begin{table*}[htp]
\centering\footnotesize
\setlength{\tabcolsep}{3.0pt}\renewcommand{\arraystretch}{1.1}%
\setlength{\aboverulesep}{0pt}\setlength{\belowrulesep}{0pt}\setlength{\extrarowheight}{0.6pt}%
\newcolumntype{g}{>{\columncolor{gray!14}}c}%

\begin{threeparttable}[htp]
\begin{subtable}[t]{0.48\linewidth}
\resizebox{0.99\linewidth}{!}{%
\begin{tabular}{lr|rrrr|r}
\toprule
Isolation & w/o tracing & ld\_preload & eBPF & strace & GDB & proxy on\tnote{a} \\
\midrule
In-process & \cellcolor[RGB]{214,240,214}+0.0\% & \cellcolor[RGB]{203,233,195}+2.3\% & \cellcolor[RGB]{227,235,175}+4.6\% & \cellcolor[RGB]{253,196,125}+72.7\% & \cellcolor[RGB]{252,187,121}+117.6\% & \cellcolor[RGB]{201,235,202}+0.9\% \\
MCP & \cellcolor[RGB]{237,235,168}+6.0\% & \cellcolor[RGB]{218,234,183}+3.5\% & \cellcolor[RGB]{215,234,186}+3.2\% & \cellcolor[RGB]{254,211,135}+35.1\% & \cellcolor[RGB]{198,233,199}+1.9\% & \cellcolor[RGB]{199,234,200}+1.5\% \\
Bwrap & \cellcolor[RGB]{241,235,164}+6.8\% & \cellcolor[RGB]{211,234,188}+2.9\% & \cellcolor[RGB]{232,235,172}+5.2\% & \cellcolor[RGB]{253,194,123}+82.3\% & \cellcolor[RGB]{253,199,127}+63.5\% & \cellcolor[RGB]{201,235,202}+0.9\% \\
MCP-Bwrap & \cellcolor[RGB]{255,225,145}+17.2\% & \cellcolor[RGB]{215,234,186}+3.2\% & \cellcolor[RGB]{211,234,188}+2.9\% & \cellcolor[RGB]{254,214,137}+30.5\% & \textit{n/a}\tnote{1} & \cellcolor[RGB]{201,235,202}+0.9\% \\
MCP-Docker & \cellcolor[RGB]{254,221,142}+21.5\% & \cellcolor[RGB]{200,234,201}+1.2\% & \cellcolor[RGB]{203,235,203}+0.7\% & \cellcolor[RGB]{206,237,207}+0.3\%\tnote{3} & \textit{n/a} & \cellcolor[RGB]{201,235,202}+0.9\% \\
MCP-Firecracker& \cellcolor[RGB]{254,213,137}+30.9\% & \cellcolor[RGB]{200,234,201}+1.3\% & \textit{n/a}\tnote{2} & \cellcolor[RGB]{252,187,122}+120.7\% & \textit{n/a} & \cellcolor[RGB]{200,234,200}+1.4\% \\
Docker & \cellcolor[RGB]{250,175,127}+237.1\% & \cellcolor[RGB]{205,236,206}+0.4\% & \cellcolor[RGB]{199,234,200}+1.5\% & \cellcolor[RGB]{232,235,172}+5.2\%\tnote{3} & \textit{n/a} & \cellcolor[RGB]{204,236,205}+0.5\% \\
LibOS & \cellcolor[RGB]{228,110,104}+3717.7\% & \textit{n/a} & \textit{n/a} & \textit{n/a} & \textit{n/a} & \cellcolor[RGB]{206,237,207}+0.3\% \\
Firecracker & \cellcolor[RGB]{226,104,98}+4547.8\% & \cellcolor[RGB]{205,236,206}+0.4\% & \textit{n/a}\tnote{2} & \cellcolor[RGB]{231,235,172}+5.1\% & \textit{n/a} & \cellcolor[RGB]{206,237,207}+0.3\% \\
MCP-SGX & \cellcolor[RGB]{206,54,53}+23485.4\% & \cellcolor[RGB]{208,237,208}+0.2\% & \cellcolor[RGB]{206,237,207}+0.3\%\tnote{3} & \cellcolor[RGB]{255,236,153}+10.0\%\tnote{3} & \textit{n/a} & \cellcolor[RGB]{205,236,206}+0.4\% \\
SGX & \cellcolor[RGB]{200,40,40}+37712.1\% & \cellcolor[RGB]{208,237,208}+0.2\% & \cellcolor[RGB]{201,234,202}+1.0\%\tnote{3} & \cellcolor[RGB]{220,234,181}+3.7\%\tnote{3} & \textit{n/a} & \cellcolor[RGB]{211,239,211}+0.1\% \\
\bottomrule
\end{tabular}}
\caption{0\% inference time}
\label{tab:overall_overhead_table_percentiles_0}
\end{subtable}
\hfill
\begin{subtable}[t]{0.48\linewidth}
\resizebox{0.99\linewidth}{!}{%
\begin{tabular}{lr|rrrr|r}
\toprule
Isolation & w/o tracing & ld\_preload & eBPF & strace & GDB & proxy on\tnote{a} \\
\midrule
In-process & \cellcolor[RGB]{214,240,214}+0.0\% & \cellcolor[RGB]{203,235,203}+0.7\% & \cellcolor[RGB]{200,234,200}+1.4\% & \cellcolor[RGB]{254,220,142}+21.8\% & \cellcolor[RGB]{254,211,135}+35.3\% & \cellcolor[RGB]{206,237,207}+0.3\% \\
MCP & \cellcolor[RGB]{198,233,199}+1.8\% & \cellcolor[RGB]{201,234,201}+1.1\% & \cellcolor[RGB]{201,234,202}+1.0\% & \cellcolor[RGB]{255,235,152}+10.5\% & \cellcolor[RGB]{203,235,204}+0.6\% & \cellcolor[RGB]{204,236,205}+0.5\% \\
Bwrap & \cellcolor[RGB]{198,233,199}+2.0\% & \cellcolor[RGB]{201,235,202}+0.9\% & \cellcolor[RGB]{199,233,200}+1.6\% & \cellcolor[RGB]{254,218,140}+24.7\% & \cellcolor[RGB]{254,223,144}+19.1\% & \cellcolor[RGB]{206,237,207}+0.3\% \\
MCP-Bwrap & \cellcolor[RGB]{232,235,172}+5.2\% & \cellcolor[RGB]{201,234,202}+1.0\% & \cellcolor[RGB]{201,235,202}+0.9\% & \cellcolor[RGB]{252,236,155}+9.2\% & \textit{n/a}\tnote{1} & \cellcolor[RGB]{206,237,207}+0.3\% \\
MCP-Docker & \cellcolor[RGB]{240,235,165}+6.5\% & \cellcolor[RGB]{205,236,206}+0.4\% & \cellcolor[RGB]{208,237,208}+0.2\% & \cellcolor[RGB]{211,239,211}+0.1\%\tnote{3} & \textit{n/a} & \cellcolor[RGB]{206,237,207}+0.3\% \\
MCP-Firecracker & \cellcolor[RGB]{252,236,155}+9.3\% & \cellcolor[RGB]{205,236,206}+0.4\% & \textit{n/a}\tnote{2} & \cellcolor[RGB]{254,210,135}+36.2\% & \textit{n/a} & \cellcolor[RGB]{205,236,206}+0.4\% \\
Docker & \cellcolor[RGB]{253,197,125}+71.1\% & \cellcolor[RGB]{211,239,211}+0.1\% & \cellcolor[RGB]{204,236,205}+0.5\% & \cellcolor[RGB]{199,233,200}+1.6\%\tnote{3} & \textit{n/a} & \cellcolor[RGB]{211,239,211}+0.1\% \\
LibOS & \cellcolor[RGB]{243,147,137}+1115.3\% & \textit{n/a} & \textit{n/a} & \textit{n/a} & \textit{n/a} & \cellcolor[RGB]{211,239,211}+0.1\% \\
Firecracker & \cellcolor[RGB]{240,141,131}+1364.3\% & \cellcolor[RGB]{211,239,211}+0.1\% & \textit{n/a}\tnote{2} & \cellcolor[RGB]{199,234,200}+1.5\% & \textit{n/a} & \cellcolor[RGB]{211,239,211}+0.1\% \\
MCP-SGX & \cellcolor[RGB]{220,91,86}+7045.6\% & \cellcolor[RGB]{214,240,214}+0.0\% & \cellcolor[RGB]{211,239,211}+0.1\%\tnote{3} & \cellcolor[RGB]{212,234,187}+3.0\%\tnote{3} & \textit{n/a} & \cellcolor[RGB]{211,239,211}+0.1\% \\
SGX & \cellcolor[RGB]{215,76,73}+11313.6\% & \cellcolor[RGB]{211,239,211}+0.1\% & \cellcolor[RGB]{206,237,207}+0.3\%\tnote{3} & \cellcolor[RGB]{201,234,201}+1.1\%\tnote{3} & \textit{n/a} & \cellcolor[RGB]{214,240,214}+0.0\% \\
\bottomrule
\end{tabular}}
\caption{70\% inference time}
\label{tab:overall_overhead_table_percentiles_70}
\end{subtable}
\par\medskip
\begin{subtable}[t]{0.48\linewidth}
\resizebox{0.99\linewidth}{!}{%
\begin{tabular}{lr|rrrr|r}
\toprule
Isolation & w/o tracing & ld\_preload & eBPF & strace & GDB & proxy on\tnote{a} \\
\midrule
In-process & \cellcolor[RGB]{214,240,214}+0.0\% & \cellcolor[RGB]{204,236,205}+0.5\% & \cellcolor[RGB]{201,235,202}+0.9\% & \cellcolor[RGB]{255,229,148}+14.5\% & \cellcolor[RGB]{254,219,141}+23.5\% & \cellcolor[RGB]{208,237,208}+0.2\% \\
MCP & \cellcolor[RGB]{200,234,201}+1.2\% & \cellcolor[RGB]{203,235,203}+0.7\% & \cellcolor[RGB]{203,235,204}+0.6\% & \cellcolor[RGB]{242,235,163}+7.0\% & \cellcolor[RGB]{205,236,206}+0.4\% & \cellcolor[RGB]{206,237,207}+0.3\% \\
Bwrap & \cellcolor[RGB]{200,234,200}+1.4\% & \cellcolor[RGB]{203,235,204}+0.6\% & \cellcolor[RGB]{201,234,202}+1.0\% & \cellcolor[RGB]{255,226,146}+16.5\% & \cellcolor[RGB]{255,231,150}+12.7\% & \cellcolor[RGB]{208,237,208}+0.2\% \\
MCP-Bwrap & \cellcolor[RGB]{217,234,184}+3.4\% & \cellcolor[RGB]{203,235,204}+0.6\% & \cellcolor[RGB]{203,235,204}+0.6\% & \cellcolor[RGB]{237,235,167}+6.1\% & \textit{n/a}\tnote{1} & \cellcolor[RGB]{208,237,208}+0.2\% \\
MCP-Docker & \cellcolor[RGB]{225,234,177}+4.3\% & \cellcolor[RGB]{208,237,208}+0.2\% & \cellcolor[RGB]{211,239,211}+0.1\% & \cellcolor[RGB]{211,239,211}+0.1\%\tnote{3} & \textit{n/a} & \cellcolor[RGB]{208,237,208}+0.2\% \\
MCP-Firecracker & \cellcolor[RGB]{238,235,167}+6.2\% & \cellcolor[RGB]{206,237,207}+0.3\% & \textit{n/a}\tnote{2} & \cellcolor[RGB]{254,218,140}+24.1\% & \textit{n/a} & \cellcolor[RGB]{206,237,207}+0.3\% \\
Docker & \cellcolor[RGB]{254,205,131}+47.4\% & \cellcolor[RGB]{211,239,211}+0.1\% & \cellcolor[RGB]{206,237,207}+0.3\% & \cellcolor[RGB]{201,234,202}+1.0\%\tnote{3} & \textit{n/a} & \cellcolor[RGB]{211,239,211}+0.1\% \\
LibOS & \cellcolor[RGB]{245,155,137}+743.5\% & \textit{n/a} & \textit{n/a} & \textit{n/a} & \textit{n/a} & \cellcolor[RGB]{211,239,211}+0.1\% \\
Firecracker & \cellcolor[RGB]{244,152,139}+909.6\% & \cellcolor[RGB]{211,239,211}+0.1\% & \textit{n/a}\tnote{2} & \cellcolor[RGB]{201,234,202}+1.0\% & \textit{n/a} & \cellcolor[RGB]{211,239,211}+0.1\% \\
MCP-SGX & \cellcolor[RGB]{225,103,97}+4697.1\% & \cellcolor[RGB]{214,240,214}+0.0\% & \cellcolor[RGB]{211,239,211}+0.1\%\tnote{3} & \cellcolor[RGB]{198,233,199}+2.0\%\tnote{3} & \textit{n/a} & \cellcolor[RGB]{211,239,211}+0.1\% \\
SGX & \cellcolor[RGB]{220,89,84}+7542.4\% & \cellcolor[RGB]{214,240,214}+0.0\% & \cellcolor[RGB]{208,237,208}+0.2\%\tnote{3} & \cellcolor[RGB]{203,235,203}+0.7\%\tnote{3} & \textit{n/a} & \cellcolor[RGB]{214,240,214}+0.0\% \\
\bottomrule
\end{tabular}}
\caption{80\% inference time}
\label{tab:overall_overhead_table_percentiles_80}
\end{subtable}
\hfill
\begin{subtable}[t]{0.48\linewidth}
\resizebox{0.99\linewidth}{!}{%
\begin{tabular}{lr|rrrr|r}
\toprule
Isolation & w/o tracing & ld\_preload & eBPF & strace & GDB & proxy on\tnote{a} \\
\midrule
In-process & \cellcolor[RGB]{214,240,214}+0.0\% & \cellcolor[RGB]{208,237,208}+0.2\% & \cellcolor[RGB]{204,236,205}+0.5\% & \cellcolor[RGB]{244,235,162}+7.3\% & \cellcolor[RGB]{255,233,151}+11.8\% & \cellcolor[RGB]{211,239,211}+0.1\% \\
MCP & \cellcolor[RGB]{203,235,204}+0.6\% & \cellcolor[RGB]{205,236,206}+0.4\% & \cellcolor[RGB]{206,237,207}+0.3\% & \cellcolor[RGB]{218,234,183}+3.5\% & \cellcolor[RGB]{208,237,208}+0.2\% & \cellcolor[RGB]{208,237,208}+0.2\% \\
Bwrap & \cellcolor[RGB]{203,235,203}+0.7\% & \cellcolor[RGB]{206,237,207}+0.3\% & \cellcolor[RGB]{204,236,205}+0.5\% & \cellcolor[RGB]{248,236,159}+8.2\% & \cellcolor[RGB]{239,235,166}+6.4\% & \cellcolor[RGB]{211,239,211}+0.1\% \\
MCP-Bwrap & \cellcolor[RGB]{199,233,200}+1.7\% & \cellcolor[RGB]{206,237,207}+0.3\% & \cellcolor[RGB]{206,237,207}+0.3\% & \cellcolor[RGB]{214,234,186}+3.1\% & \textit{n/a}\tnote{1} & \cellcolor[RGB]{211,239,211}+0.1\% \\
MCP-Docker & \cellcolor[RGB]{201,233,196}+2.2\% & \cellcolor[RGB]{211,239,211}+0.1\% & \cellcolor[RGB]{211,239,211}+0.1\% & \cellcolor[RGB]{214,240,214}+0.0\%\tnote{3} & \textit{n/a} & \cellcolor[RGB]{211,239,211}+0.1\% \\
MCP-Firecracker & \cellcolor[RGB]{214,234,186}+3.1\% & \cellcolor[RGB]{211,239,211}+0.1\% & \textit{n/a}\tnote{2} & \cellcolor[RGB]{255,232,150}+12.1\% & \textit{n/a} & \cellcolor[RGB]{211,239,211}+0.1\% \\
docker & \cellcolor[RGB]{254,219,141}+23.7\% & \cellcolor[RGB]{214,240,214}+0.0\% & \cellcolor[RGB]{208,237,208}+0.2\% & \cellcolor[RGB]{204,236,205}+0.5\%\tnote{3} & \textit{n/a} & \cellcolor[RGB]{214,240,214}+0.0\% \\
LibOS & \cellcolor[RGB]{248,167,131}+371.8\% & \textit{n/a} & \textit{n/a} & \textit{n/a} & \textit{n/a} & \cellcolor[RGB]{214,240,214}+0.0\% \\
Firecracker & \cellcolor[RGB]{247,164,133}+454.8\% & \cellcolor[RGB]{214,240,214}+0.0\% & \textit{n/a}\tnote{2} & \cellcolor[RGB]{204,236,205}+0.5\% & \textit{n/a} & \cellcolor[RGB]{214,240,214}+0.0\% \\
MCP-SGX & \cellcolor[RGB]{234,124,116}+2348.5\% & \cellcolor[RGB]{214,240,214}+0.0\% & \cellcolor[RGB]{214,240,214}+0.0\%\tnote{3} & \cellcolor[RGB]{201,234,202}+1.0\%\tnote{3} & \textit{n/a} & \cellcolor[RGB]{214,240,214}+0.0\% \\
SGX & \cellcolor[RGB]{228,110,103}+3771.2\% & \cellcolor[RGB]{214,240,214}+0.0\% & \cellcolor[RGB]{211,239,211}+0.1\%\tnote{3} & \cellcolor[RGB]{205,236,206}+0.4\%\tnote{3} & \textit{n/a} & \cellcolor[RGB]{214,240,214}+0.0\% \\
\bottomrule
\end{tabular}}
\caption{90\% inference time}
\label{tab:overall_overhead_table_percentiles_90}
\end{subtable}
\par\smallskip
\textsuperscript{a}\,For Deep-Research dataset only
\textsuperscript{1}\,Continuous crashes of SB prevent evaluation
\textsuperscript{2}\,Guest kernel is not Ebpf enabled
\textsuperscript{3}\,Tracing Loader
\caption{Median of mean overheads of isolation and tracing type for 0, 70\% 80\% and 90\% inference time. Inference time measured as a percentage of a run without isolation. Applied to each run as the time of the corresponding in-process run.}
\label{tab:overall_overhead_table_percentiles}
\end{threeparttable}
\vspace{-2em}
\end{table*}

% \begin{figure}[htp]
% \centering
% \includegraphics[width=0.9\linewidth]{plots/setup_boxplot.pdf}
% \label{fig:setup_sandbox}
% \caption{Setup times per isolation type. MCP versions add a constant-time overhead for the startup. Note this start up is a one time cost per run and not per-toolcall. MCP SGX has improved startup time, as the additional time for MCP startup is compensated by having to compile only a single enclave manifest. LibOS Shows large differences because of the LibOS rootfs depends on the datasets tools, making it a very fast setup for Alethia/Claude/Crush, where the tools are few, or without dependencies. }
% \end{figure}

\section{Swapping idle agents}
\begin{figure*}[h]
    \centering
    \includegraphics[width=1\linewidth]{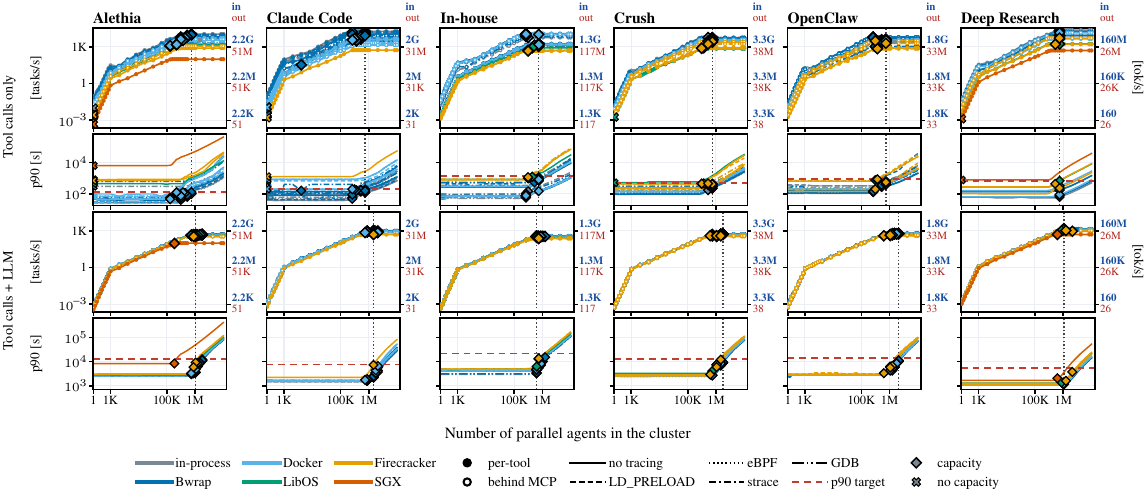}
    \caption{Large cluster as in \Cref{fig:agentic-cluster-sim-replay}, but with every agent kept in memory while it waits for the LLM (bottom row).}
    \label{fig:tool-frontier-noswap}
\end{figure*}

\label[appendix]{app:swap}
With the recorded LLM time, an agent waiting for inference holds its memory but no core, so memory limits the cluster while most cores idle.
\Cref{fig:agentic-cluster-sim-replay} therefore swaps idle agents to the node's NVMe and the network store (\Cref{sec:simulation}).
\Cref{fig:tool-frontier-noswap} shows the same simulation with every agent kept in memory, and \Cref{tab:swap} compares the baseline in both.
Swapping lets the large cluster hold up to four times as many agents at its capacity, but finishes only 9 to 24\% more tasks per second (a median of 10\% over all combinations, up to 32\%).
The gain is small because the node's one NVMe becomes the next bottleneck.
A large node seats 768 agents, and each wake-up reads a 2\,GB image at 6\,GB/s, so for four of the six datasets the NVMe is busy almost all the time at capacity and a wake-up waits 18 to 102\,s.
Crush and OpenClaw, with fewer long LLM waits, leave it 41 to 60\% busy.
On the small cluster, with 128 seats per node, the NVMe stays below a third busy and swapping raises capacity by a median of 27\%.
Most LLM waits last only 9 to 42\,s, so suspending sooner does not pay off: on the small cluster, suspending Crush agents after 10\,s keeps the NVMe busy all the time and cuts throughput to 40\% of that without swapping.

% \clearpage

\begin{table}[h]
  \centering
  \caption{Large cluster with recorded LLM time, without isolation or tracing: capacity (tasks/s) and agents present at capacity, with every agent kept in memory and with swapping, and how busy each node's NVMe is with swapping.}
  \label{tab:swap}
  \footnotesize
  \begin{tabular}{@{}lrrrrr@{}}
    \toprule
    & \multicolumn{2}{c}{In memory} & \multicolumn{3}{c}{With swapping} \\
    \cmidrule(lr){2-3}\cmidrule(l){4-6}
    Dataset & tasks/s & agents & tasks/s & agents & NVMe busy \\
    \midrule
    Alethia & 515 & 1.0M & 640 & 2.1M & 100\% \\
    Claude Code & 1{,}023 & 1.5M & 1{,}176 & 2.1M & 99\% \\
    In-house & 359 & 0.6M & 399 & 1.8M & 99\% \\
    Crush & 543 & 1.8M & 596 & 1.8M & 41\% \\
    OpenClaw & 613 & 2.1M & 668 & 2.1M & 60\% \\
    Deep research & 1{,}451 & 1.0M & 1{,}622 & 4.2M & 98\% \\
    \bottomrule
  \end{tabular}
\end{table}

\section{Tool-call simulation on the small cluster}
\begin{figure*}[htp]
    \centering
    \includegraphics[width=1\linewidth]{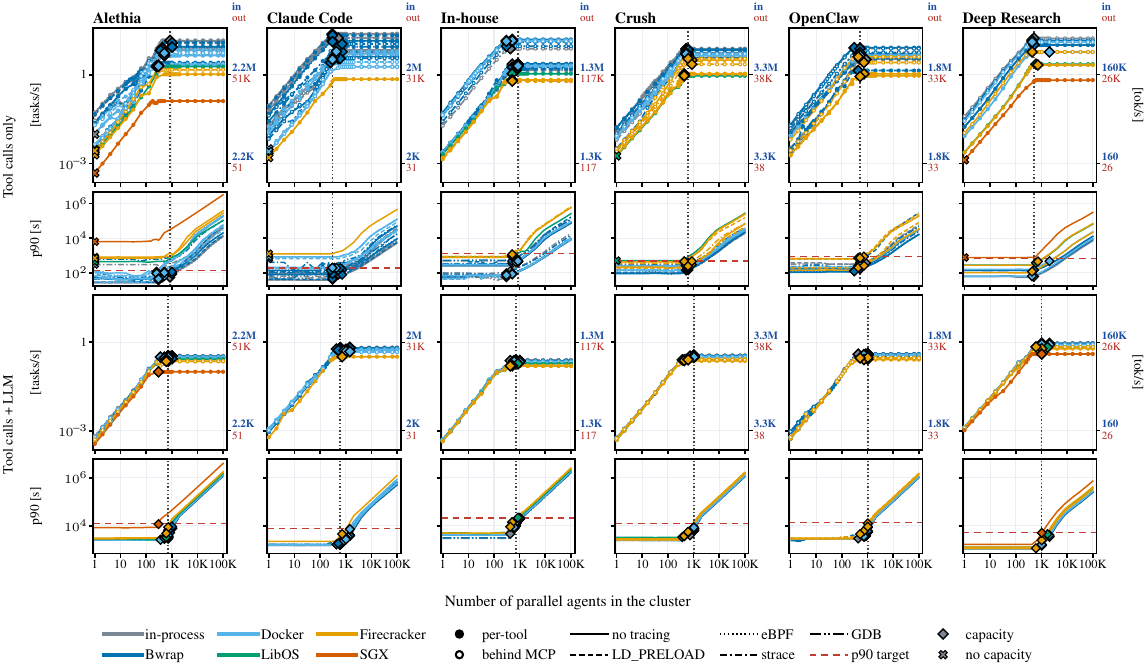}
    \caption{Small cluster (four nodes, 256 cores): as \Cref{fig:agentic-cluster-sim-replay}, against 1 to 100K agents present, with every agent kept in memory (no swapping).}
    \label{fig:tool-frontier-small}
\end{figure*}

\label[appendix]{app:small-cluster}
The small cluster in \Cref{tab:sim-params} consists of two clusters of two nodes. Each node has two 32-core sockets with SMT (two threads at 65\,\% efficiency, so 83 CPU slots), 256\,GB of memory, and 200\,GB/s of memory bandwidth.
An agent takes 2\,GB plus its isolation's overhead of 0 to 0.6\,GB, so a node seats at most 128 agents.
Users arrive and leave as on the large cluster, with Pareto gaps ($\alpha = 1.3$) and a median stay of 20 minutes.
We sweep 1 to 100K users present in powers of two, with quarter-octave steps around each curve's bend, and simulate all four nodes.
\Cref{fig:tool-frontier-small} shows the results in the layout of \Cref{fig:agentic-cluster-sim-replay}.
With tool calls only, the curves saturate with 304 to 861 users present, and each combination keeps nearly the same share of the capacity as on the large cluster; with LLM time, they saturate with 609 to 1{,}024 users, when every seat is taken.

% \begin{figure*}[h]
%     \centering
%     \includegraphics[width=1\linewidth]{figures/tool-frontier-small-hybrid.pdf}
%     \caption{Simulation on the small cluster (four nodes, 256 cores, 1 to 100{,}000 agents), tool calls only (top) and with recorded LLM time (bottom); otherwise as \Cref{fig:agentic-cluster-sim-replay}.}
%     \label{fig:tool-frontier-small}
% \end{figure*}
% \newpage

\section{Cluster simulator: all parameters and metrics}
\label[appendix]{app:sim}
\Cref{tab:sim-params} in \Cref{sec:simulation} groups the parameters that matter most for our results.
\Cref{tab:sim-params-all} lists the parameters of the simulation for both clusters, and \Cref{tab:sim-metrics} lists every metric it reports.
The swapping parameters apply only to the setting with LLM time.

\begin{table*}[h]
  \centering
  \caption{Every metric the simulator reports, per combination and number of agents present. Time splits sum to the mean task latency.}
  \label{tab:sim-metrics}
  \footnotesize
  \begin{tabular}{@{}>{\raggedright\arraybackslash}p{0.14\textwidth}>{\raggedright\arraybackslash}p{0.82\textwidth}@{}}
    \toprule
    Group & Metrics \\
    \midrule
    Throughput & tasks and tool calls per second; input and output tokens per second (tokens per task from the traces) \\
    Latency & P50, P90, P99, and mean task latency \\
    Time split & seat wait, wake-up (restoring a swapped agent), setup, CPU queue, CPU run, network; LLM time as recorded \\
    Utilization & cores, memory (seats), memory bandwidth; with swapping, NVMe and the link to the store \\
    Residency & with swapping, per node and time-averaged: agents in memory, on NVMe, and in the store; restores from NVMe and from the store, suspensions, and moves to the store per second \\
    Population & mean and peak users present; users turned away above the ceiling \\
    Run status & infeasible (no agent fits on a node) \\
    \bottomrule
  \end{tabular}
\end{table*}

\begin{table*}[h]
  \centering
  \caption{Parameters of the simulation behind \Cref{fig:agentic-cluster-sim-replay,fig:tool-frontier-small}, for the small and the large cluster, and where each comes from (measured, estimated, catalog, or chosen).}
  \label{tab:sim-params-all}
  \footnotesize
  \begin{tabular}{@{}>{\raggedright\arraybackslash}p{0.10\textwidth}>{\raggedright\arraybackslash}p{0.30\textwidth}>{\raggedright\arraybackslash}p{0.13\textwidth}>{\raggedright\arraybackslash}p{0.13\textwidth}>{\raggedright\arraybackslash}p{0.24\textwidth}@{}}
    \toprule
    Group & Parameter & Small cluster & Large cluster & Source and note \\
    \midrule
    Topology & clusters $\times$ nodes per cluster & $2\times2$ & $16\times64$ & chosen \\
        & CPUs per node $\times$ cores per CPU & $2\times32$ & $2\times96$ & chosen \\
        & SMT: threads per core; per-thread efficiency & 2; 0.65 & same & estimated \\
        & CPU slots per node & 83 & 250 & derived: cores $\times$ threads $\times$ efficiency \\
    \midrule
    Memory & memory per node & 256\,GB & 1.5\,TB & chosen \\
        & per agent $m_\text{agent}$; per isolation $m_\text{iso}$ & 2\,GB; 0--0.6\,GB & same & estimated, $m_\text{iso}$ per mechanism \\
        & agent seats per node & 128 & 768 & derived: $\lfloor M_\text{node}/(m_\text{agent}+m_\text{iso})\rfloor$ \\
        & memory bandwidth per CPU; drawn per busy core & 100; 0.9--2.1\,GB/s & 460; same & catalog; measured \\
    \midrule
    Swapping & suspend to NVMe after idle; sooner if a resuming agent needs the seat & \multicolumn{2}{>{\raggedright\arraybackslash}p{\dimexpr0.26\textwidth+2\tabcolsep\relax}}{2\,min; 30\,s} & chosen; LLM-time setting only \\
        & move to the network store after idle & \multicolumn{2}{>{\raggedright\arraybackslash}p{\dimexpr0.26\textwidth+2\tabcolsep\relax}}{30\,min} & chosen; new agents start there \\
        & NVMe per node: bandwidth; latency & \multicolumn{2}{>{\raggedright\arraybackslash}p{\dimexpr0.26\textwidth+2\tabcolsep\relax}}{6\,GB/s; 0.3\,ms} & catalog; shared by restores and writes \\
        & link to the store per node: bandwidth; latency & \multicolumn{2}{>{\raggedright\arraybackslash}p{\dimexpr0.26\textwidth+2\tabcolsep\relax}}{25\,GB/s (200\,Gb/s IB); 2\,ms} & catalog; image is the agent's memory \\
    \midrule
    Users & arrivals and stays & \multicolumn{2}{>{\raggedright\arraybackslash}p{\dimexpr0.26\textwidth+2\tabcolsep\relax}}{Pareto, $\alpha = 1.3$; median stay 20\,min} & chosen; a user leaves after the task it is on \\
        & users present (swept) & 1--100K & 1--10M & powers of two, quarter-octave steps at each bend \\
        & ceiling on users present & \multicolumn{2}{>{\raggedright\arraybackslash}p{\dimexpr0.26\textwidth+2\tabcolsep\relax}}{$4\times$ the mean} & chosen; later arrivals are turned away \\
    \midrule
    Workload & tasks and their tool calls & \multicolumn{2}{>{\raggedright\arraybackslash}p{\dimexpr0.26\textwidth+2\tabcolsep\relax}}{recorded traces, six datasets} & measured (\Cref{tab:datasets}) \\
        & tool-call time per combination, setup per task & \multicolumn{2}{>{\raggedright\arraybackslash}p{\dimexpr0.26\textwidth+2\tabcolsep\relax}}{replayed} & measured (\Cref{sec:framework}) \\
        & core share of a network-bound call & \multicolumn{2}{>{\raggedright\arraybackslash}p{\dimexpr0.26\textwidth+2\tabcolsep\relax}}{0.15} & estimated; the rest waits off the core \\
        & LLM time between calls (second setting) & \multicolumn{2}{>{\raggedright\arraybackslash}p{\dimexpr0.26\textwidth+2\tabcolsep\relax}}{as recorded in each trace} & measured; holds memory, not a core \\
        & input and output tokens per task & \multicolumn{2}{>{\raggedright\arraybackslash}p{\dimexpr0.26\textwidth+2\tabcolsep\relax}}{per dataset} & measured from the traces \\
    \midrule
    Run & nodes simulated & all 4 & 16 of 1{,}024 & nodes share nothing; throughput scaled \\
        & tasks measured per point; warm-up & \multicolumn{2}{>{\raggedright\arraybackslash}p{\dimexpr0.26\textwidth+2\tabcolsep\relax}}{$2N$ (1K--20K); $N$ tasks and $3\times$ the longest replay} & chosen; $N$ users present \\
        & capacity target & \multicolumn{2}{>{\raggedright\arraybackslash}p{\dimexpr0.26\textwidth+2\tabcolsep\relax}}{P90 $5\times$ the single-agent P90} & chosen; without isolation or tracing \\
        & random seed & \multicolumn{2}{>{\raggedright\arraybackslash}p{\dimexpr0.26\textwidth+2\tabcolsep\relax}}{fixed} & one seeded run per point \\
    \bottomrule
  \end{tabular}
\end{table*}

% \begin{figure}[t]
%     \centering
%     \includegraphics[width=0.6\columnwidth]{figures/tool-capacity.pdf}
%     \caption{Tool call capacity of each combination relative to no isolation and no tracing, from the sweeps of \Cref{fig:agentic-cluster-sim-replay}.
%     Capacity is the highest throughput at which the p90 task latency stays under the dataset's target.
%     Each marker is one dataset, the grey bar spans the datasets, and the black tick is their median; $\times$ marks a dataset on which the combination misses the target at every load.
%     Rows are sorted by the median; flagged replays and combinations measured on only one dataset are left out.}
%     \label{fig:tool-capacity}
% \end{figure}

% \fi

\end{document}